\RequirePackage{iftex}
\documentclass[11pt,a4paper]{article}
\ifpdftex\pdfoutput=1\fi %

\usepackage{jcappub} %
\makeatletter\gdef\@fpheader{Prepared for submission}\makeatother %

\usepackage{bm}
\usepackage{xcolor}
\usepackage{multirow}

\newcommand{\Mirr}{M_{\rm irr}}
\newcommand{\Erad}{E_{\rm rad}}
\newcommand{\Erot}{E_{\rm rot}}
\newcommand{\ahat}{\hat a}
\newcommand{\rhat}{\hat r}

\title{Energy bookkeeping in black-hole growth}

\author[a,1]{S.-R. Zhang\,\href{https://orcid.org/0000-0003-0368-384X}{\includegraphics[width=0.8em]{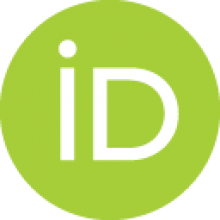}},\note{Corresponding author.}}
\author[b]{and Jose F. Rodriguez-Ruiz\,\href{https://orcid.org/0000-0003-3627-5084}{\includegraphics[width=0.8em]{orcid-ID.png}}}

\affiliation[a]{ICRANet, Piazza della Repubblica 10, I-65122 Pescara, Italy}
\affiliation[b]{Departamento de F\'{\i}sica, Universidad Antonio Nari\~no, Cra 3 Este \# 47A--15, Bogot\'a D.C. 110231, Colombia}

\emailAdd{shurui.zhang@icranet.org}
\emailAdd{jrodriguez154@uan.edu.co}

\abstract{Accretion and mergers make black holes (BHs) grow, and in doing so they release energy and change the rotational energy that the BH holds. We give a systematic account of how the mass-energy supplied in these processes is divided among three channels: the energy radiated to infinity, the rotational energy stored in the BH, which is in principle extractable, and the irreducible mass, which is locked in irreversibly. For prograde conservative accretion through the innermost stable circular orbit, the rotational energy gained exceeds the radiated energy over the broad spin range \(0.0722<\ahat<0.9993\), the result preserved by radiation-reaction corrections up to just below the corresponding saturation spins. Numerical-relativity merger fits show that, for quasicircular nonspinning binaries, stored rotational energy in the remnant exceeds radiated energy for mass ratios \(q\gtrsim0.0894\); this relation also holds across most of the eccentricities and spin configurations explored. Observationally, this relation is satisfied by all binary BH mergers with released source parameters in the LIGO–Virgo–KAGRA catalogs from GWTC-1 through GWTC-5.0. Our studies connect BH mechanics (thermodynamics), growth, and energy extraction, showing that across most astrophysically relevant parameters, BH growth builds a rotational reservoir larger than the energy it directly radiates. This result helps us understand energy supply and transfer in extreme environments and enables studies of energy extraction from BHs to be more astrophysically meaningful.}
\keywords{GR black holes, astrophysical black holes, accretion, gravitational waves / sources}

\begin{document}
\maketitle
\flushbottom

\section{Introduction}
\label{sec:intro}
A rotating black hole (BH) is a sink for matter and, at the same time, a store of energy. Part of the mass of a Kerr BH \cite{1963PhRvL..11..237K} is tied to its spin and can in principle be returned to the outside world. This possibility was first demonstrated by the Penrose process \cite{1969NCimR...1..252P,1971NPhS..229..177P}, and it underlies the standard models of relativistic jets \cite{1977MNRAS.179..433B} and may relate to accelerating particles to very high energies in the vicinity of BHs \cite{2000PhRvL..85..912L,2011ApJ...730..123L}. Extracting this energy places specific demands on the external conditions: the Blandford--Znajek process needs an ordered magnetic field anchored on the horizon \cite{1977MNRAS.179..433B,2004MNRAS.350..427K}; the Penrose process needs a particle to break up inside the ergosphere in such a way that one fragment is absorbed with negative energy \cite{1969NCimR...1..252P,1971NPhS..229..177P,wald1974energy}. Moreover, they share one limitation: neither can deliver more energy than the BH holds. How large the rotational reservoir of an astrophysical BH is, and how it was filled, are therefore questions that come before any model of extraction.

Astrophysical BHs gain their mass and angular momentum, and thus acquire rotational energy, mainly by accreting gas and merging with other BHs \cite{2002MNRAS.335..965Y,2003ApJ...585L.101H,2008ApJ...684..822B,2010A&ARv..18..279V}. The same two processes are also among the most powerful sources of radiation known. For instance, accretion powers X-ray binaries \cite{1972Natur.235...37W,1972Natur.235..271B}, active galactic nuclei \cite{1969Natur.223..690L}, and tidal disruption events \cite{1988Natur.333..523R}, while binary BH mergers are the loudest sources of gravitational waves (GWs) detected so far \cite{2016PhRvL.116f1102A}. Every episode of growth thus has two energetic outcomes. Some energy leaves the system promptly, as electromagnetic (EM) radiation or as GWs, while the rotational energy held by the BH awaits delayed extraction.
The first outcome is quantified by the radiative efficiency, which has been a textbook quantity for half a century. The second has received much less attention, and the two have rarely been set side by side. The two quantities could be equally important; they essentially reflect fundamental properties of BH dynamics and thermodynamics, respectively, and their comparison can further reveal the fundamental relation describing how energy is partitioned in the strong-field regime. We do so here by asking a basic but overlooked question: how is the mass-energy supplied to a growing BH divided between the part that is radiated, the part that is stored in extractable form, and the part that is lost irreversibly to the hole? We call this three-way account the energy bookkeeping of BH growth.

The obstacle to such an account is that the ``rotational energy'' of a BH is not a Newtonian concept. Mass and angular momentum enter the Kerr geometry nonlinearly, and there is no kinetic-energy formula that isolates the contribution of the spin. The separation that is needed was provided by Christodoulou and Ruffini \cite{1970PhRvL..25.1596C,1971PhRvD...4.3552C}. Their mass-energy formula splits the mass $M$ into the irreducible mass $\Mirr$, which no classical process acting on a single BH can lower, and the remainder,
\begin{equation}
    \Erot\equiv M-\Mirr ,
    \label{eq:Erotdef}
\end{equation}
which is the maximum possible energy that can be extracted and is reached only in the limit of reversible transformations. Because $\Mirr^2$ is proportional to the horizon area \cite{1971PhRvL..26.1344H} and to the BH entropy \cite{1973PhRvD...7.2333B}, the growth of $\Mirr$ also measures how irreversible a given process is. Following $M$ and $\Mirr$ together therefore fixes both the size of the reservoir and the price paid to change it. This approach has been used to track the depletion of the reservoir during energy extraction, where the unavoidable growth of $\Mirr$ lowers the energy that can actually be extracted \cite{2024CQGra..41m5019Z,2025PhRvL.134h1403R,2025PhRvR...7a3203R}. In this paper, we apply it to the opposite process, the filling of the reservoir by accretion and mergers, and reveal a general yet nontrivial energy relation: across most of the astrophysically relevant parameter space, BH growth builds a rotational reservoir larger than the energy it directly radiates.

The paper is organized as follows. Section~\ref{sec:accretion} treats accretion: the change of the irreducible mass under particle capture, the conservative accretion from the innermost stable circular orbit, the resulting three energy channels, and the correction due to photon capture. Section~\ref{sec:emri} presents the infall of massive particles into BHs, corresponding to extreme mass-ratio inspirals (EMRIs). The energy bookkeeping due to GW corrections and the saturation spin near extremality are provided. Section~\ref{sec:merger} sets up the energy budget of a binary merger, gives the diagnostics for nonspinning, eccentric and spinning binaries in turn, and compares them with the mergers observed so far. We discuss the results in section~\ref{sec:discussion} and conclude in section~\ref{sec:conclusions}. Geometric units, $G=c=1$, are used throughout.

\section{Energy bookkeeping for accretion process}
\label{sec:accretion}
We begin with a BH that grows by capturing matter whose own gravity can be neglected. Section~\ref{sec:mirr} recalls the mass-energy formula, the meaning of the irreducible mass, and its change when a particle is captured. Section~\ref{sec:spinrule} shows how the direction of the spin evolution can be read from the changes of $M$ and $\Mirr$. Sections~\ref{sec:isco} and \ref{sec:channels} apply these results to conservative accretion from the innermost stable circular orbit and derive the three energy channels, and section~\ref{sec:photon} adds the correction due to the disk radiation that the BH recaptures.

\subsection{Irreducible mass and its change under particle capture}
\label{sec:mirr}
In spheroidal Boyer-Lindquist coordinates \((t,r,\theta,\phi)\), the Kerr BH metric reads~\cite{1968PhRv..174.1559C}
\begin{equation}
    \mathrm{d} s^2 = -\left(1-\frac{2Mr}{\Sigma}\right)\mathrm{d}t^2
    +\frac{\Sigma}{\Delta}\mathrm{d}r^2+\Sigma\,\mathrm{d}\theta^2
    +\frac{A}{\Sigma}\sin^2\theta\,\mathrm{d}\phi^2 -\frac{4aMr}{\Sigma}\sin^2\theta\,\mathrm{d}t\,\mathrm{d}\phi ,
    \label{eq:Smetric}
\end{equation}
where \(\Sigma=r^2+a^2\cos^2\theta\), \(\Delta=r^2-2Mr+a^2\), \(A=(r^2+a^2)^2-\Delta a^2\sin^2\theta\), and \(a=J/M\). We use geometric units \(G=c=1\).

The mass-energy formula~\cite{1970PhRvL..25.1596C,1971PhRvD...4.3552C,1971PhRvL..26.1344H} for a Kerr BH of mass $M$ and angular momentum $J$ is
\begin{equation}
    M^2=\Mirr^2+\frac{J^2}{4\Mirr^2},
    \label{eq:SMbh}
\end{equation}
or equivalently
\begin{equation}
    \Mirr^2=\frac{1}{2}Mr_+,\qquad
    r_+=M+\sqrt{M^2-a^2},
    \label{eq:SMirr}
\end{equation}
where $r_+$ is the radius of the outer event horizon. Throughout the paper we use the dimensionless quantities $\ahat\equiv a/M$, $\rhat\equiv r/M$ and $\rhat_+\equiv r_+/M=1+\sqrt{1-\ahat^2}$.

The irreducible mass $\Mirr$ first appeared as a constant of integration in the analysis of the capture of a particle by a Kerr BH~\cite{1970PhRvL..25.1596C}. It keeps its value only when the particle is absorbed from the state of lowest energy that is available at the horizon, and it grows in every other case~\cite{1970PhRvL..25.1596C,Misner:1973prb}. Transformations of the first kind are called reversible, because their effect on the BH can in principle be undone; all others are irreversible. No classical process acting on a single BH lowers $\Mirr$. Since the area of the horizon is $A=16\pi\Mirr^2$, this statement is Hawking's area theorem~\cite{1971PhRvL..26.1344H}, and with the identification of the area with the BH entropy~\cite{1973PhRvD...7.2333B} it is the second law of BH mechanics~\cite{1973CMaPh..31..161B}. For a system of several BHs the theorem constrains the total area, that is, the sum of the $\Mirr^2$, and not the sum of the irreducible masses. This difference matters for mergers and we return to it in section~\ref{sec:merger}.

Equation~\eqref{eq:SMbh} gives $M\geq\Mirr$, with equality for $J=0$. The difference $\Erot=M-\Mirr$ of Eq.~\eqref{eq:Erotdef} is the energy that reversible transformations could remove while bringing the BH to a Schwarzschild state of mass $\Mirr$. It is known as the rotational~\cite{camenzind2007compact}, extractable~\cite{2019ApJ...886...82R} or transformable~\cite{2024CQGra..41m5019Z} energy of the BH. At fixed $M$ it increases monotonically with the spin and reaches its maximum, $(1-1/\sqrt2)M\simeq0.29\,M$, for an extremal BH. Any real extraction process raises $\Mirr$ and therefore recovers less than $\Erot$~\cite{2024CQGra..41m5019Z,2025PhRvL.134h1403R,2025PhRvR...7a3203R}, so $\Erot$ is an upper bound on what can be taken out and the natural measure of the size of the reservoir. Differentiating Eq.~\eqref{eq:Erotdef},
\begin{equation}
    \mathrm{d}\Erot=\mathrm{d}M-\mathrm{d}\Mirr ,
    \label{eq:dErotdef}
\end{equation}
so the change of the reservoir in any process is fixed once the changes of $M$ and of $\Mirr$ are known.

The infinitesimal variation of Eq.~\eqref{eq:SMirr} is
\begin{equation}
    \mathrm{d}\Mirr^2=
    \frac{Mr_+}{\sqrt{M^2-a^2}}
    \left(\mathrm{d}M-\Omega_+\,\mathrm{d}J\right),
    \qquad
    \Omega_+=\frac{a}{2Mr_+},
    \label{eq:SdMirr2}
\end{equation}
where $\Omega_+$ is the angular velocity of the horizon. Equation~\eqref{eq:SdMirr2} is the first law of BH mechanics~\cite{1973CMaPh..31..161B} written in terms of $\Mirr$. If the BH captures a particle with energy \(E\ll M\) and angular momentum \(L\ll J\), then \(\mathrm{d}M=E\) and \(\mathrm{d}J=L\), so
\begin{equation}
    \mathrm{d}\Mirr=
    \sqrt{\frac{\rhat_+}{2}}\,
    \frac{E-\Omega_+L}{\sqrt{1-\ahat^2}}\geq0 .
    \label{eq:SdMirr}
\end{equation}
The inequality holds because every particle that crosses the horizon on a future-directed trajectory has $E\geq\Omega_+L$~\cite{1970PhRvL..25.1596C,1971PhRvD...4.3552C}; the equality corresponds to the reversible transformations described above. Writing \(\omega=E/L\), the change of the irreducible mass per unit change of the mass is
\begin{equation}
    \frac{\mathrm{d}\Mirr}{\mathrm{d}M}=
    \sqrt{\frac{\rhat_+}{2}}\,
    \frac{1-\Omega_+/\omega}{\sqrt{1-\ahat^2}} .
    \label{eq:SdMirrdM}
\end{equation}
It depends on the captured particle only through the ratio $\omega$ of its energy to its angular momentum. Together with Eq.~\eqref{eq:dErotdef}, Eq.~\eqref{eq:SdMirrdM} gives the fraction $1-\mathrm{d}\Mirr/\mathrm{d}M$ of the energy delivered to the BH that goes into the rotational reservoir.

\subsection{Spin evolution in terms of the mass and the irreducible mass}
\label{sec:spinrule}
The pair $(M,\Mirr)$ describes a Kerr BH as completely as the pair $(M,J)$. Solving Eq.~\eqref{eq:SMbh} for the spin gives
\begin{equation}
    \ahat=\pm\,2x\sqrt{1-x^2},
    \qquad
    x\equiv\frac{\Mirr}{M},\qquad \frac{1}{\sqrt2}\leq x\leq1 ,
    \label{eq:ahat}
\end{equation}
so that $x=1$ for a Schwarzschild BH and $x=1/\sqrt2$ for an extremal one. The direction in which a process drives the spin can therefore be read from $\mathrm{d}M$ and $\mathrm{d}\Mirr$ alone. Differentiating Eq.~\eqref{eq:ahat},
\begin{equation}
    \mathrm{d}|\ahat|=\frac{2\,(2x^2-1)}{\sqrt{1-x^2}}\;
    \frac{x\,\mathrm{d}M-\mathrm{d}\Mirr}{M} .
    \label{eq:dahat}
\end{equation}
The prefactor is non-negative. For a process with $\mathrm{d}\Mirr>0$ we therefore have:
\begin{itemize}
    \item[(i)] $|\ahat|$ increases if $\mathrm{d}M/\mathrm{d}\Mirr>M/\Mirr$;
    \item[(ii)] $|\ahat|$ decreases if $\mathrm{d}M/\mathrm{d}\Mirr<M/\Mirr$;
    \item[(iii)] $|\ahat|$ is stationary if $\mathrm{d}M/\mathrm{d}\Mirr=M/\Mirr$.
\end{itemize}
In case (iii) the mass and the irreducible mass grow in a fixed proportion and the BH evolves self-similarly, with a constant dimensionless spin that we denote by $\ahat_{\rm stable}$. At $\ahat=0$ the prefactor of Eq.~\eqref{eq:dahat} diverges while the second factor vanishes, and the spin change is obtained directly from
\begin{equation}
    \mathrm{d}\ahat=\frac{\mathrm{d}J-2a\,\mathrm{d}M}{M^2} ,
    \label{eq:dahat1}
\end{equation}
which is positive whenever $L>0$. The comparison of $\mathrm{d}M/\mathrm{d}\Mirr$ with $M/\Mirr$ is the irreducible-mass diagnostic that we use in the rest of the paper to locate stable spins.

\subsection{ISCO capture in the conservative approximation}
\label{sec:isco}
In a geometrically thin disk the gas moves inward through a sequence of nearly circular equatorial orbits and radiates the binding energy that it loses, until it reaches the innermost stable circular orbit, from which it falls into the BH. In the conservative approximation the gas is assumed to cross the horizon with the energy and the angular momentum that it had at that orbit~\cite{1970Natur.226...64B}. We let $\ahat$ take either sign, with $\ahat>0$ for a BH that rotates in the same sense as the orbit (prograde accretion) and $\ahat<0$ for the opposite case (retrograde accretion).

For equatorial circular orbits, \(\theta=\pi/2\), the radial effective potential is~\cite{1971ESRSP..52...45R,1974bhgw.book.....R}
\begin{equation}
    V_{\rm eff}
    =1-\frac{2}{\rhat}
    +\frac{\tilde L^2-\ahat^2(\tilde E^2-1)}{\rhat^2}
    -\frac{2(\tilde L-\ahat\tilde E)^2}{\rhat^3},
    \label{eq:SVeff}
\end{equation}
with radial equation
\begin{equation}
    \tilde E^2=\left(\frac{\mathrm{d}r}{\mathrm{d}\tau}\right)^2+V_{\rm eff}.
    \label{eq:Sradial}
\end{equation}
Here \(\tilde E=E/\mathrm{d}\mu\), \(\tilde L=L/(\mathrm{d}\mu\,M)\), and \(\tau\) is proper time. Circular orbits satisfy \(\mathrm{d}r/\mathrm{d}\tau=0\) and \(\partial V_{\rm eff}/\partial r=0\), which give~\cite{1971ESRSP..52...45R,1972ApJ...178..347B,1974bhgw.book.....R}
\begin{subequations}
\begin{align}
    \tilde E
    &=\frac{\rho^3-2\rho\pm\ahat}
    {\rho^{3/2}\sqrt{\rho^3-3\rho\pm2\ahat}},\\
    \tilde L
    &=\pm
    \frac{\rho^4\mp2\ahat\rho+\ahat^2}
    {\rho^{3/2}\sqrt{\rho^3-3\rho\pm2\ahat}},
\end{align}
\label{eq:SELcircular}
\end{subequations}
where \(\rho=\sqrt{\rhat}\), and the upper/lower signs correspond to co-/counter-rotating orbits. The innermost stable circular orbit (ISCO) radius is~\cite{1972ApJ...178..347B}
\begin{subequations}
\begin{align}
    \rhat_{\rm ISCO}
    &=3+Z_2\mp\sqrt{(3-Z_1)(3+Z_1+2Z_2)},\\
    Z_1
    &=1+(1-\ahat^2)^{1/3}
    \left[(1+\ahat)^{1/3}+(1-\ahat)^{1/3}\right],\\
    Z_2&=\sqrt{3\ahat^2+Z_1^2}.
\end{align}
\label{eq:SrISCO}
\end{subequations}
The ISCO energy and angular momentum can also be written as~\cite{2022PhRvL.129p1101M}
\begin{subequations}
\begin{align}
    \tilde E_{\rm ISCO}
    &=\left(1-\frac{2}{3\rhat_{\rm ISCO}}\right)^{1/2},\\
    \tilde L_{\rm ISCO}
    &=2\sqrt{3}\left(1-\frac{2\ahat}{3\rho_{\rm ISCO}}\right).
\end{align}
\label{eq:SELISCO}
\end{subequations}
For a Schwarzschild BH, \(\rhat_{\rm ISCO}=6\), \(\tilde E_{\rm ISCO}=2\sqrt{2}/3\), and \(\tilde L_{\rm ISCO}=2\sqrt{3}\). For an extremal Kerr BH with prograde accretion, \(\rhat_{\rm ISCO}=\rhat_+=1\), \(\tilde E_{\rm ISCO}=\sqrt{3}/3\), and \(\tilde L_{\rm ISCO}=2\sqrt{3}/3\).

\begin{figure}[htbp]
    \centering
    \includegraphics[width=1.0\linewidth,clip]{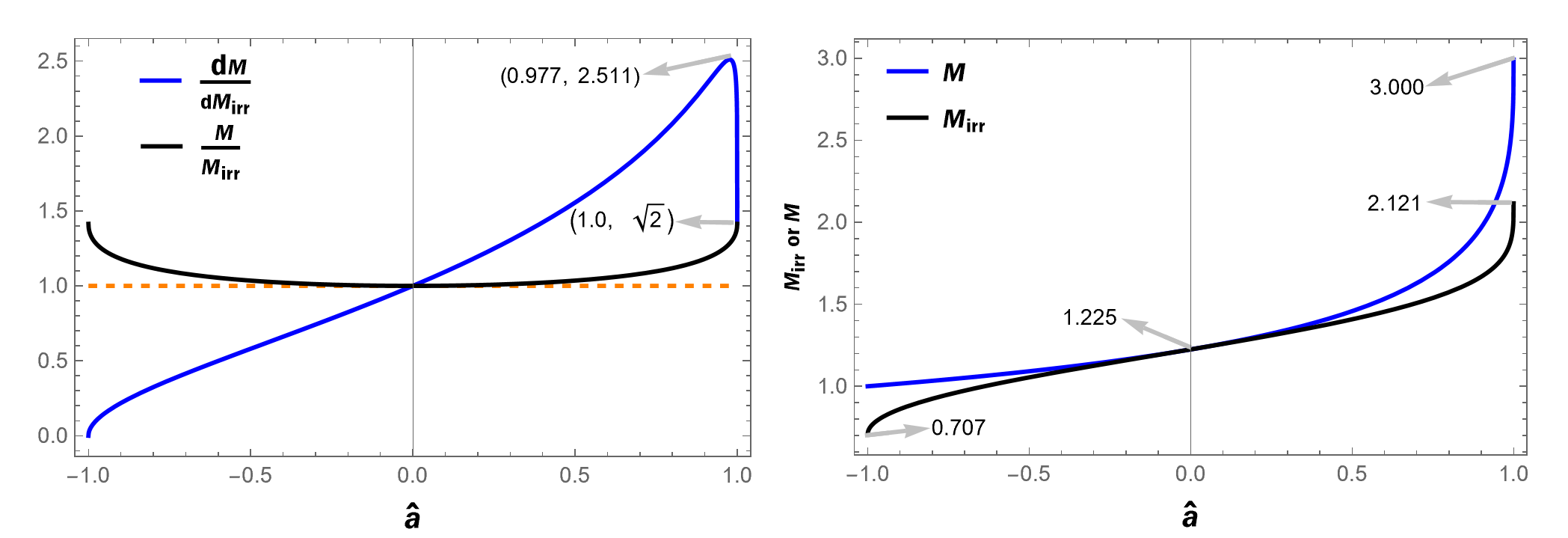}
    \caption{Conservative accretion from the ISCO as a function of the BH spin; negative $\ahat$ denotes retrograde accretion. Left panel: $\mathrm{d}M/\mathrm{d}\Mirr$ (blue) compared with $M/\Mirr$ (black). The dashed line marks unity, above which the rotational energy increases. The blue curve peaks at $\ahat\simeq0.977$ and meets the black one at $\ahat=1$, where both equal $\sqrt2$. Right panel: mass (blue) and irreducible mass (black) along the evolution, which always proceeds toward larger $\ahat$. The curves are normalized to the mass at $\ahat=-1$; for any other initial spin they are to be renormalized to the initial mass.}
    \label{fig:dMdMir}
\end{figure}

Assuming no further energy or angular-momentum losses between the ISCO and the horizon, Eq.~\eqref{eq:SdMirrdM} becomes
\begin{equation}
    \left(\frac{d\Mirr}{dM}\right)_{\rm ISCO}
    =
    \sqrt{\frac{\rhat_+}{2}}\,
    \frac{1-\Omega_+/\omega_{\rm ISCO}}{\sqrt{1-\ahat^2}},
    \qquad
    \omega_{\rm ISCO}=\frac{E_{\rm ISCO}}{L_{\rm ISCO}} .
    \label{eq:SdMirrdMISCO}
\end{equation}
This is the irreducible-mass diagnostic for conservative accretion. Its inverse, $\mathrm{d}M/\mathrm{d}\Mirr$, is compared with $M/\Mirr$ in the left panel of Fig.~\ref{fig:dMdMir}.

For prograde accretion $\mathrm{d}M/\mathrm{d}\Mirr$ lies above $M/\Mirr$ at every spin $0<\ahat<1$, so by the criterion of section~\ref{sec:spinrule} the BH is always spun up. The quantity $\mathrm{d}M/\mathrm{d}\Mirr$ is not monotonic. It rises from unity at $\ahat=0$ to a maximum of $2.511$ at $\ahat\simeq0.977$ and then drops steeply to $\sqrt2$ at $\ahat=1$, where it meets $M/\Mirr$. At moderate and high spins a large part of the energy brought by the gas thus goes into the rotational reservoir and only a small part into the irreducible mass, but this advantage is lost in a narrow interval just below extremality. For retrograde accretion $\mathrm{d}M/\mathrm{d}\Mirr<M/\Mirr$, so $|\ahat|$ decreases, and the capture is strongly irreversible: $\mathrm{d}M/\mathrm{d}\Mirr\to0$ for $\ahat\to-1$. The only stable spin of the conservative model is therefore $\ahat_{\rm stable}=1$.

The evolution of a BH that accretes a finite amount of matter follows from Eq.~\eqref{eq:dahat1}. With $\mathrm{d}M=E$ and $\mathrm{d}J=L$,
\begin{equation}
    \frac{\mathrm{d}M}{\mathrm{d}\ahat}
    =
    \frac{\tilde\omega M}{1-2\ahat\tilde\omega},
    \qquad
    \tilde\omega\equiv M\omega=\frac{\tilde E}{\tilde L},
    \label{eq:SdMda}
\end{equation}
and for conservative accretion
\begin{equation}
    M
    =
    M_0\exp\left[
    \int_{\ahat_0}^{\ahat}
    \frac{\tilde\omega_{\rm ISCO}}
    {1-2\ahat'\tilde\omega_{\rm ISCO}}\,\mathrm{d}\ahat'
    \right],
    \label{eq:SMevol}
\end{equation}
where \(M_0\) and \(\ahat_0\) are the initial mass and spin. Inserting \(M(\ahat)\) into Eq.~\eqref{eq:SMirr} gives \(\Mirr(\ahat)\). Both functions are shown in the right panel of Fig.~\ref{fig:dMdMir}.
A BH that starts at $\ahat=-1$ reaches $\ahat=1$ after its mass and its irreducible mass have each grown by a factor of $3$. A BH that starts without spin reaches extremality after its mass has grown by a factor of $\sqrt6\simeq2.45$~\cite{1970Natur.226...64B}, which requires an accreted rest mass of $1.846\,M_0$. For any other initial spin the growth factor is smaller than $3$. Once $\ahat=1$ is reached, $\mathrm{d}M/\mathrm{d}\Mirr=\sqrt2=M/\Mirr$ and the BH grows self-similarly: its mass keeps increasing for as long as accretion through the ISCO continues, while its dimensionless spin stays fixed.

\subsection{Three energy channels in conservative accretion}
\label{sec:channels}
\begin{figure}[htbp]
    \centering
    \includegraphics[width=1.0\linewidth,clip]{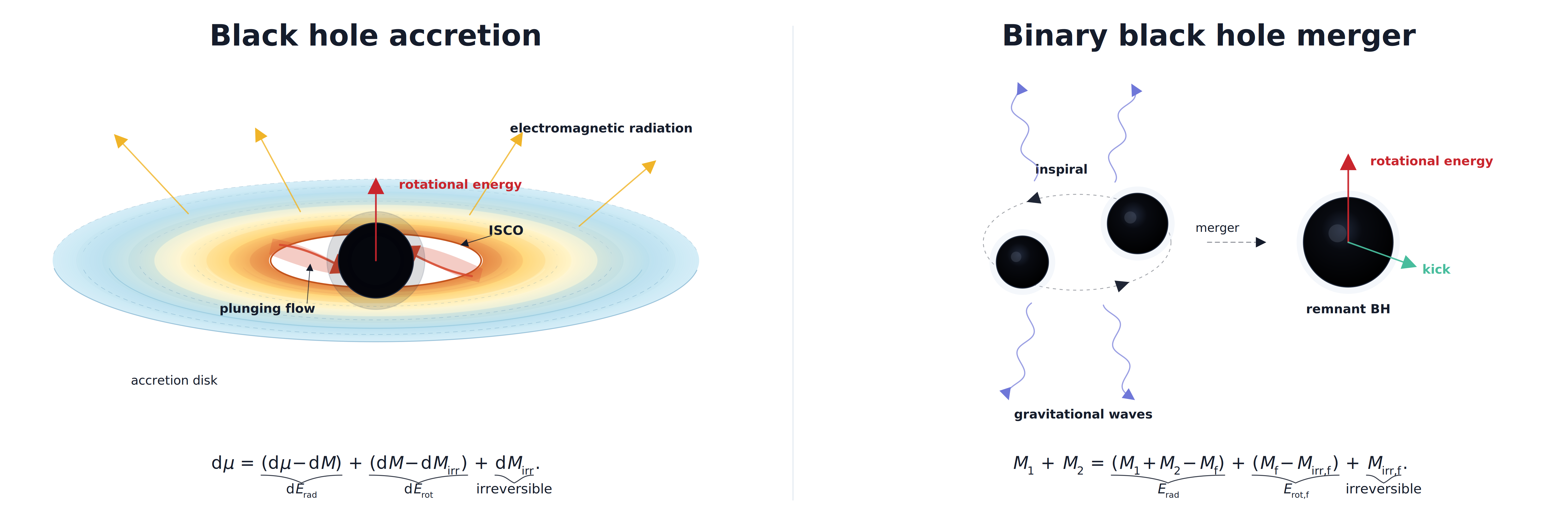}
    \caption{Schematic diagram of the mass-energy bookkeeping in BH growth. Left: accretion. Gas of rest mass $\mathrm{d}\mu$ drifts inward through the disk, radiates on its way to the ISCO and then plunges into the BH. The rest mass is divided into the energy radiated, $\mathrm{d}\Erad=\mathrm{d}\mu-\mathrm{d}M$, the rotational energy gained by the BH, $\mathrm{d}\Erot=\mathrm{d}M-\mathrm{d}\Mirr$, and the increase of the irreducible mass, $\mathrm{d}\Mirr$. Right: binary BH merger. The initial mass $M_1+M_2$ is divided into the energy $\Erad=M_1+M_2-M_{\rm f}$ lost during the inspiral, the merger and the ringdown, which is carried by GWs apart from the small kinetic energy of the recoil (kick) of the remnant, the rotational energy of the remnant, $E_{\rm rot,f}=M_{\rm f}-M_{\rm irr,f}$, and its irreducible mass $M_{\rm irr,f}$. In both processes the first part leaves the system promptly, the second is stored in the BH and remains available for later extraction, and the third is locked in irreversibly.}
    \label{fig:diagram}
\end{figure}
\begin{table}[h]
\caption{Three mass-energy bookkeeping channels for conservative accretion at selected representative spin values. $\mathrm{d}\Erad/\mathrm{d}\mu$ is the well-known radiative efficiency of accretion. $\mathrm{d}\Erot/\mathrm{d}\mu$ represents the energy-storage efficiency. $\mathrm{d}M_{\mathrm{irr}}/\mathrm{d}\mu$ is the fraction irreversibly locked into the black hole. Columns 4–8 correspond to the intersections between any two of the three curves shown in Fig.~\ref{fig:bookkeeping}.}
\label{tab:3channels}
\centering
\resizebox{\textwidth}{!}{%
\begin{tabular}{ccccccccc}
\hline\hline
$\hat{a}$ & $-1$ & 0 & 0.0722 & 0.7619 & 0.9956 & 0.9993 & 0.9998 & 1 \\
\hline
$\frac{\mathrm{d} E_{\rm rad}}{\mathrm{d} \mu}$ & $1-\frac{5}{3 \sqrt{3}}$ & $1-\frac{2 \sqrt{2}}{3}$ & 0.059627 & 0.114038 & 0.295373 & 0.348065 & 0.371461 & $1-\frac{1}{\sqrt{3}}$ \\
$\frac{\mathrm{d} E_{\rm rot}}{\mathrm{d} \mu}$ & $-\infty$ & 0 & 0.059627 & 0.442981 & 0.409253 & 0.348065 & 0.314270 & 0.169102 \\
$\frac{\mathrm{d} M_{\rm irr}}{\mathrm{d} \mu}$ & $\infty$ & $\frac{2 \sqrt{2}}{3}$ & 0.880746 & 0.442981 & 0.295373 & 0.303871 & 0.314270 & 0.408248 \\
\hline\hline
\end{tabular}%
}
\end{table}
\begin{figure}[htbp]
    \centering
    \includegraphics[width=0.9\linewidth,clip]{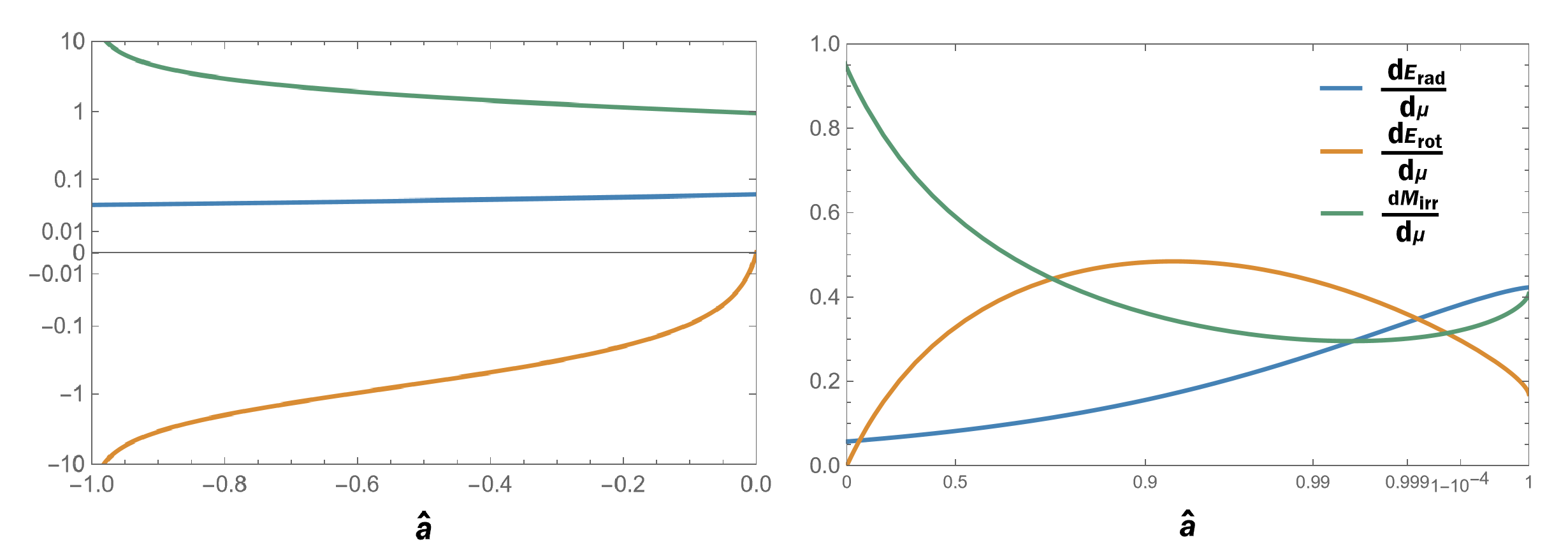}
    \caption{Three mass-energy bookkeeping channels for conservative accretion. The left panel corresponds to retrograde accretion ($\hat{a}<0$), with the $y$-axis shown on a symmetric logarithmic scale. The right panel corresponds to prograde accretion ($\hat{a}>0$), with the $x$-axis shown on a power-law scale. }
    \label{fig:bookkeeping}
\end{figure}
We now turn to the energy budget. Let $\mathrm{d}\mu$ be the rest mass of an element of gas that is accreted. The BH mass increases by $\mathrm{d}M=\tilde E_{\rm ISCO}\,\mathrm{d}\mu$, and the remainder, $\mathrm{d}\Erad\equiv\mathrm{d}\mu-\mathrm{d}M$, is the binding energy that the gas has radiated on its way from large distances to the ISCO. The part of $\mathrm{d}M$ that enters the rotational reservoir is $\mathrm{d}\Erot=\mathrm{d}M-\mathrm{d}\Mirr$, Eq.~\eqref{eq:dErotdef}, and the rest increases the irreducible mass.

Fig.~\ref{fig:diagram} shows the general schematic diagram for mass-energy bookkeeping in BH growth. The partition of the accreted rest mass $\mathrm{d}\mu$ into three channels, $\mathrm{d}\mu=(\mathrm{d}\mu-\mathrm{d}M)+(\mathrm{d}M-\mathrm{d}\Mirr)+\mathrm{d}\Mirr$ (i.e., the formula in the left panel of Fig.~\ref{fig:diagram}), can be rewritten as
\begin{equation}
     1 = \frac{\mathrm{d}\Erad}{\mathrm{d}\mu} +  \frac{\mathrm{d}\Erot}{\mathrm{d}\mu}+ \frac{\mathrm{d}\Mirr}{\mathrm{d}\mu}
     = \left (1-\frac{\mathrm{d} M}{\mathrm{d} \mu} \right) + \left (\frac{\mathrm{d} M}{\mathrm{d} \mu} - \frac{\mathrm{d} M_{\rm irr}}{\mathrm{d} \mu}\right) + \frac{\mathrm{d} M_{\rm irr}}{\mathrm{d} \mu}.
    \label{eq:dErot}
\end{equation}
Then, the three terms can be obtained separately as functions of spin based on the conserved quantities at the ISCO and the change in irreducible mass. In the above equation, the first term, $\mathrm{d}\Erad/\mathrm{d}\mu = 1 -\tilde{E}_{\mathrm{ISCO}}$,
is the well-known radiative efficiency of accretion and measures the energy released promptly. The second term, $\mathrm{d}\Erot/\mathrm{d}\mu$, which we
call the energy-storage efficiency, measures the energy banked in the rotational reservoir for deferred, and at most partial, extraction; to our knowledge it has not previously been given explicitly as a function of spin or compared with the radiative efficiency. The third term, $\mathrm{d}M_{\mathrm{irr}}/\mathrm{d}\mu$, is the fraction locked irreversibly into the hole.
 
The numerical results are shown in Fig.~\ref{fig:bookkeeping}. Throughout the entire prograde accretion regime ($0<\hat{a}<1$), the ordering of these three mass--energy channels varies with the BH spin, and all six possible permutations are realized over different spin ranges. When the three mass--energy channels change order, i.e., at the intersections, the corresponding spins and values of three mass-energy channels are given in Table~\ref{tab:3channels}.
While throughout the entire retrograde accretion regime ($-1<\hat{a}<0$), $\mathrm{d} \Erot$ is always negative; the $\mathrm{d}M_{\rm irr}$ is always larger than $\mathrm{d}E_{\rm rad}$, and even larger than the rest mass $\mathrm{d} \mu$ when $\hat{a}<-0.061$, signifying a highly irreversible process. For an extremal Kerr BH, retrograde accretion leads to a divergent reduction in rotational energy, and $\frac{\mathrm{d}M_{\rm irr}}{\mathrm{d} \mu}$ tends to infinity.

The behaviour of the three channels has a simple reading. At $\ahat=0$ the horizon does not rotate, $\Omega_+=0$, and the whole of $\mathrm{d}M$ goes into the irreducible mass: a Schwarzschild BH has no rotational reservoir, and the first increments of angular momentum add to it only at second order in the spin. The energy-storage efficiency then rises quickly. It overtakes the radiative efficiency at $\ahat=0.0722$ and reaches its maximum, $0.484$, at $\ahat\simeq0.926$, where the radiative efficiency is $0.171$. Closer to extremality it falls again, to $0.169$ at $\ahat=1$, while the radiative efficiency keeps rising to $1-1/\sqrt3\simeq0.423$, so that the two curves cross a second time at $\ahat=0.9993$. Following the right panel of Fig.~\ref{fig:bookkeeping} from left to right, the three channels are ordered as $\mathrm{d}\Mirr>\mathrm{d}\Erad>\mathrm{d}\Erot$ for $\ahat<0.0722$, $\mathrm{d}\Mirr>\mathrm{d}\Erot>\mathrm{d}\Erad$ up to $\ahat=0.7619$, $\mathrm{d}\Erot>\mathrm{d}\Mirr>\mathrm{d}\Erad$ up to $0.9956$, $\mathrm{d}\Erot>\mathrm{d}\Erad>\mathrm{d}\Mirr$ up to $0.9993$, $\mathrm{d}\Erad>\mathrm{d}\Erot>\mathrm{d}\Mirr$ up to $0.9998$, and $\mathrm{d}\Erad>\mathrm{d}\Mirr>\mathrm{d}\Erot$ beyond. The last three orderings are confined to $\ahat>0.9956$.

The comparison that concerns us most is the one between the energy radiated and the energy stored,
\begin{equation}
    \frac{\mathrm{d}\Erad}{\mathrm{d}\Erot}
    =\frac{1-\tilde E_{\rm ISCO}}{\tilde E_{\rm ISCO}-\mathrm{d}\Mirr/\mathrm{d}\mu} ,
    \label{eq:ratioacc}
\end{equation}
which is the ratio of the radiative efficiency to the energy-storage efficiency. It can be read from Fig.~\ref{fig:bookkeeping} as the ratio of the curve of $\mathrm{d}\Erad/\mathrm{d}\mu$ to that of $\mathrm{d}\Erot/\mathrm{d}\mu$. For retrograde accretion the ratio is negative, because the gas spins the BH down and rotational energy is removed from the reservoir instead of being added to it. For prograde accretion the ratio diverges for $\ahat\to0^+$, falls below unity at $\ahat=0.0722$, has a broad minimum of $0.2426$ at $\ahat=0.6137$, returns to unity at $\ahat=0.9993$, and ends at $2(\sqrt3-1)/(2-\sqrt2)\simeq2.4994$ at $\ahat=1$. Over the whole interval
\begin{equation}
    0.0722<\ahat<0.9993
    \label{eq:spinrange}
\end{equation}
a prograde-accreting BH therefore gains more rotational energy than the accretion flow radiates, and around the minimum it gains about four times as much. The interval contains nearly all the spins that an accreting BH passes through: the lower limit is passed once an initially nonrotating BH has accreted about $2\%$ of its mass, and the upper limit lies very close to extremality, where it is modified by the capture of disk photons (section~\ref{sec:photon}).

The same conclusion holds for an accretion episode of finite duration. Consider a BH of mass $M_0$ that is initially nonrotating and is spun up to extremality. With Eq.~\eqref{eq:SMevol}, the final mass is $M_{\rm f}=\sqrt6\,M_0$, the final irreducible mass is $M_{\rm irr,f}=M_{\rm f}/\sqrt2$, and the accreted rest mass is $\Delta\mu=\int\mathrm{d}M/\tilde E_{\rm ISCO}=1.846\,M_0$. The energy radiated is $\Erad=M_0+\Delta\mu-M_{\rm f}=0.397\,M_0$, and the rotational energy stored is $E_{\rm rot,f}=M_{\rm f}-M_{\rm irr,f}=0.717\,M_0$, so that
\begin{equation}
    \frac{\Erad}{E_{\rm rot,f}}
    =\frac{M_0+\Delta\mu-M_{\rm f}}{M_{\rm f}-M_{\rm irr,f}}
    \simeq0.5533 .
    \label{eq:ratiofinite}
\end{equation}
Although the first and the last stages of the spin-up have $\mathrm{d}\Erad>\mathrm{d}\Erot$, the complete process stores about $1.8$ times the energy that it radiates. The deficit of the first stage is made up early: the energy radiated since $\ahat=0$ already equals the rotational energy accumulated when the spin reaches $\ahat\simeq0.14$, after the accretion of a rest mass of about $0.045\,M_0$.

\subsection{Photon capture correction for accretion}
\label{sec:photon}
The conservative model is an idealization. In particular, it lets the BH reach $\ahat=1$ after the accretion of a finite rest mass, which the third law of BH mechanics does not allow~\cite{1973CMaPh..31..161B}. It nevertheless gives a well-defined reference, and the corrections to it can be computed. The first correction comes from the radiation of the disk itself. Part of the photons emitted by the disk are captured by the BH, and they change its mass and its angular momentum. Thorne~\cite{1974ApJ...191..507T} showed that the captured photons carry, on average, less angular momentum per unit energy than the BH needs to keep spinning up, so that the spin saturates at an equilibrium value $\ahat\simeq0.998$ and not at unity.

We extend the conservative-accretion result by incorporating the correction from disk photons that are recaptured by the BH, following Thorne~\cite{1974ApJ...191..507T}.
For a steady, geometrically thin Novikov--Thorne disk extending from $\hat r_{\rm ISCO}$ to infinity, the local emitted energy per unit disk area follows the standard torque-balance relation~\cite{1974ApJ...191..499P}, whose integral over the full semi-infinite disk gives the capture-independent total efficiency $1-\tilde E_{\rm ISCO}$ exactly. Photon trajectories are ray-traced from each emission radius out to $r=3\times10^4 M$, beyond which capture becomes negligible and all emission is taken to escape without being separately traced. Radiation is emitted at each radius either isotropically or with the electron-scattering-atmosphere law $I(u)\propto1+2u$ ($u=\cos\Theta$, the local emission angle to the disk normal), sampled on the physical flux-weighted measure $u\,du\,d\phi$ with a 48-point Gauss--Legendre quadrature in $u$ (via $u=\sqrt v$, so $u\,du\to dv/2$) and 96 uniform points in $\phi$.
\begin{figure}[htbp]
    \centering
    \includegraphics[width=0.9\linewidth,clip]{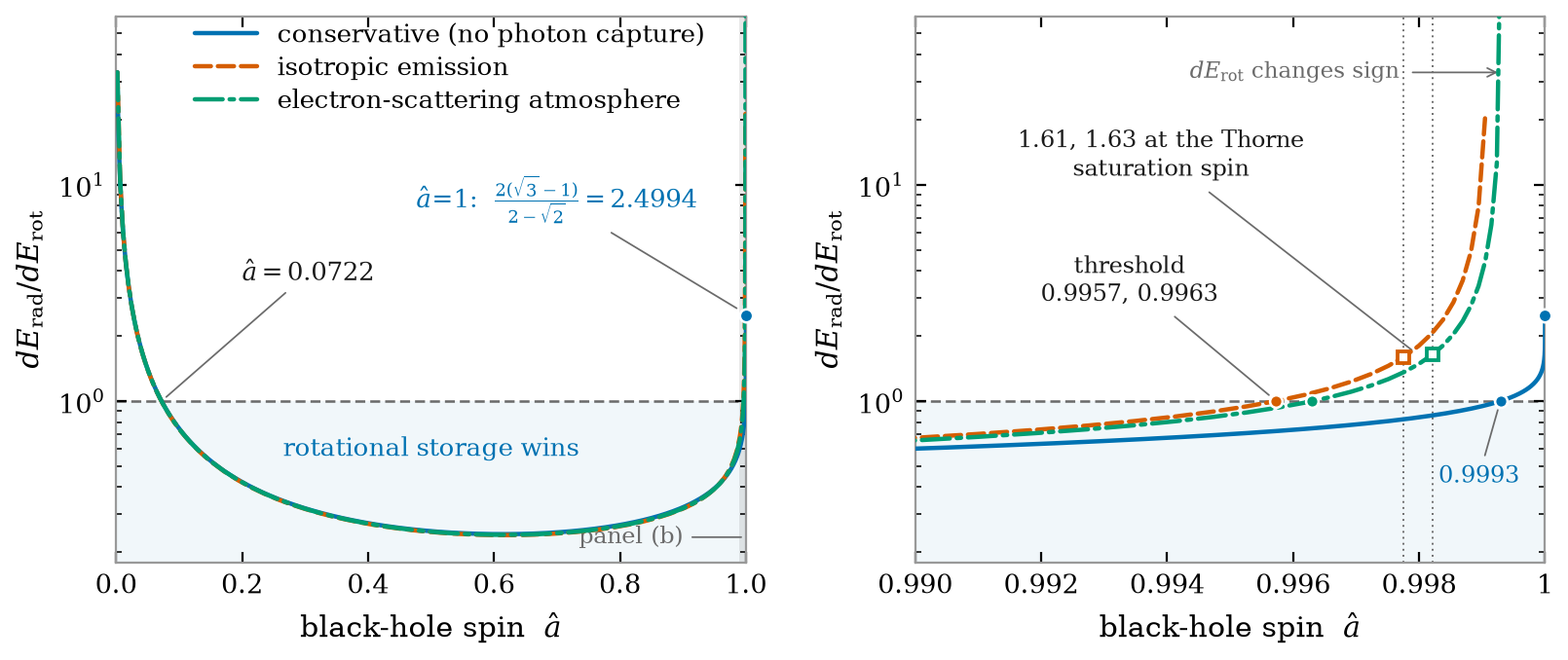}
    \caption{Ratios of the radiated to the stored rotational energy, $\mathrm{d}E_{\rm rad}/\mathrm{d}E_{\rm rot}$, for prograde ISCO accretion as a function of BH spin $\hat a$. Blue solid: conservative accretion (no photon capture), reaching the exact extremal limit $2(\sqrt3-1)/(2-\sqrt2)=2.4994$ (filled circle at $\hat a=1$). Orange dashed and green dot-dashed: Thorne's~\cite{1974ApJ...191..507T} thin-disk corrections for isotropic and electron-scattering-atmosphere emission, respectively, shown where $\mathrm{d}E_{\rm rot}>0$. The horizontal dashed line marks $\mathrm{d}E_{\rm rad}/\mathrm{d}E_{\rm rot}=1$, and the shaded region indicates $\mathrm{d}E_{\rm rot}>\mathrm{d}E_{\rm rad}$. Left: full spin range; the conservative curve crosses unity at $\hat a=0.0722$. Right: zoom near extremality. Filled circles mark the upper unity crossings at $\hat a=0.99573$, $0.99630$, and $0.99929$ for the isotropic, electron-scattering, and conservative cases, respectively; open squares mark the Thorne equilibrium spins, $\hat a=0.99775$ and $0.99821$. The disk-capture curves terminate at $\hat a=0.999109$ and $0.999316$, respectively, where $\mathrm{d}E_{\rm rot}=\mathrm{d}M-\mathrm{d}M_{\rm irr}$ changes sign.}
    \label{fig:thindisk}
\end{figure}

At each of $\sim$130 disk radii (log-spaced in $\hat r-\hat r_{\rm ISCO}$) and each direction, the emitted photon's conserved quantities are obtained from the local circular-orbit tetrad of the disk fluid~\cite{1972ApJ...178..347B}. Writing $\tilde E_{\rm circ}(\hat r)$, $\tilde L_{\rm circ}(\hat r)$ for the standard dimensionless Kerr circular-orbit specific energy and angular momentum at radius $r$ (the same functions as $\tilde E_{\rm ISCO}=\tilde E_{\rm circ}(\hat r_{\rm ISCO})$, $\tilde L_{\rm ISCO}=\tilde L_{\rm circ}(\hat r_{\rm ISCO})$, evaluated at general $\hat r$), and
\begin{equation}
\hat g_{tt}=-\Bigl(1-\frac2{\hat r}\Bigr),\quad
\hat g_{t\phi}=-\frac{2\hat a}{\hat r},\quad
\hat g_{\phi\phi}=\hat r^2+\hat a^2+\frac{2\hat a^2}{\hat r}
\end{equation}
for the dimensionless equatorial Kerr metric components, with $N=\sqrt{\hat g_{\phi\phi}+\tilde L_{\rm circ}^2}$ and $e^t_{(\phi)}=(\hat g_{t\phi}-\tilde L_{\rm circ}\tilde E_{\rm circ})/N$ the (dimensionless) azimuthal tetrad leg, a photon emitted along local direction $(n_z,n_r,n_\phi)=(u,\sqrt{1-u^2}\cos\Phi,\sqrt{1-u^2}\sin\Phi)$ carries conserved quantities $E_\gamma,L_\gamma,Q_\gamma$. Since a null geodesic's trajectory depends only on the ratios $L_\gamma/E_\gamma$ and $Q_\gamma/E_\gamma^2$, we normalize the photon's own locally emitted energy to unity and measure $L_\gamma$ in units of $M$ and $Q_\gamma$ in units of $M^2$, giving the dimensionless
\begin{equation}
\tilde E_\gamma=\tilde E_{\rm circ}-n_\phi e^t_{(\phi)},\quad
\tilde L_\gamma=\tilde L_{\rm circ}+n_\phi N,\quad
\tilde Q_\gamma=(\hat r\,n_z)^2 .
\label{eq:photonEL}
\end{equation}
Capture versus escape is decided exactly, without integrating the null geodesic, from the sign of the radial potential
\begin{equation}
R(\hat r)=\tilde E_\gamma^2\hat r^4+(\hat a^2 \tilde E_\gamma^2-\tilde L_\gamma^2-\tilde Q_\gamma)\hat r^2
+2[(\tilde L_\gamma-\hat a \tilde E_\gamma)^2+\tilde Q_\gamma]\hat r-\hat a^2 \tilde Q_\gamma
\label{eq:Rpotential}
\end{equation}
at its critical points (the real roots of the cubic $R'(\hat r)=0$, solved in closed form). An outgoing photon ($n_r>0$ at emission) escapes to infinity iff $R\ge0$ at every radius from the emission point outward; an ingoing photon ($n_r<0$) escapes iff it first encounters a turning point ($R=0$) outside the horizon, beyond which the same outward condition applies, and is otherwise captured. In both cases $\tilde E_\gamma>0$ is required, since photons with $\tilde E_\gamma\le0$ can never reach infinity. Weighting captured photons by the local disk emissivity and quadrature weights gives the captured energy and angular-momentum flux per unit accreted rest mass, $\tilde E_{\rm cap}\equiv E_{\rm cap}/d\mu$ and $\tilde L_{\rm cap}\equiv L_{\rm cap}/(M d\mu)$, so the BH gains
\begin{equation}
\mathrm{d}M=(\tilde E_{\rm ISCO}+\tilde E_{\rm cap}) \mathrm{d} \mu,\qquad
\mathrm{d}J=(\tilde L_{\rm ISCO}+\tilde L_{\rm cap}) M \mathrm{d} \mu;
\end{equation}
$\mathrm{d}M_{\rm irr}$ then follows from Eq.~\eqref{eq:SdMirr2}.

The ratios of the radiated to stored rotational energy for thin-disk accretion are shown in Fig.~\ref{fig:thindisk} and compared with those for conservative accretion. We locate the Thorne equilibrium (saturation) spins, defined by $\mathrm{d}J-2\hat aM \mathrm{d}M=0$ ($\hat a=0.99775$ for isotropic emission and $0.99821$ for electron-scattering emission), by bisection directly on the underlying $\mathrm{d}J-2\hat aM \mathrm{d}M$ relation, independent of the coarser grid used for plotting. The resulting spins converge to better than $10^{-5}$ in $\hat a$ against the angular- and radial-quadrature resolutions. The spins at which $\mathrm{d}E_{\rm rad}/\mathrm{d}E_{\rm rot}=1$ shift to $\hat a=0.99573$ and $0.99630$, respectively.

With photon capture the energy that reaches infinity is $\mathrm{d}\Erad=\mathrm{d}\mu-\mathrm{d}M=(1-\tilde E_{\rm ISCO}-\tilde E_{\rm cap})\,\mathrm{d}\mu$, smaller than in the conservative case, and the rotational energy gained, $\mathrm{d}\Erot=\mathrm{d}M-\mathrm{d}\Mirr$, is also smaller, because the captured photons deliver less angular momentum per unit energy than the gas does. Away from the equilibrium spin both changes are small and the curves of Fig.~\ref{fig:thindisk} follow the conservative one; the lower crossing at $\ahat=0.0722$ is not affected. Near the equilibrium spin the reduction of $\mathrm{d}\Erot$ dominates. The ratio returns to unity at $\ahat\simeq0.996$, below the equilibrium spin, and $\mathrm{d}\Erot$ itself changes sign slightly above it. The interval in which the BH stores more than the disk radiates thus becomes
\begin{equation}
    0.0722<\ahat<0.996 ,
    \label{eq:spinrangethin}
\end{equation}
with the upper limit at $0.99573$ for isotropic emission and $0.99630$ for an electron-scattering atmosphere. A BH that has settled at the equilibrium spin and grows self-similarly radiates more energy than it adds to its reservoir: the ratio at the equilibrium spin is $1.61$ for isotropic emission and $1.63$ for an electron-scattering atmosphere (right panel of Fig.~\ref{fig:thindisk}). This is the one accretion state of astrophysical interest in which the relation is reversed; it occupies a narrow interval of spin, but a BH fed for long enough by a thin disk will end in it.

\section{GW corrections to massive-article accretion}
\label{sec:emri}
EMRIs are the natural link between accretion and mergers. A compact body of mass $\mu$ orbiting a BH of mass $M\gg\mu$ is still a small perturbation of the Kerr geometry, so that the capture formulae of section~\ref{sec:accretion} apply to it, but it loses energy and angular momentum by emitting GWs and not by radiating photons. Throughout this section the mass ratio is $q\equiv\mu/M$.

To lowest order in $q$ the body descends adiabatically through a sequence of circular geodesics and reaches the ISCO having radiated the energy $(1-\tilde E_{\rm ISCO})\,\mu$ in GWs. This is the same expression as the radiative efficiency of a thin disk. The conservative bookkeeping of section~\ref{sec:channels} therefore describes an EMRI in the limit $q\to0$, with the rest mass $\mathrm{d}\mu$ replaced by $\mu$ and with the radiated energy carried by GWs. Corrections appear because the inspiral does not end abruptly at the ISCO. The body crosses a transition region in which it continues to radiate while its radial motion becomes important, and it reaches the horizon with an energy and an angular momentum slightly smaller than $E_{\rm ISCO}$ and $L_{\rm ISCO}$. The deficits scale as a fractional power of $q$. They modify $\omega=E/L$ and hence $\mathrm{d}\Mirr/\mathrm{d}M$ through Eq.~\eqref{eq:SdMirrdM}, and they add to the radiated energy. We evaluate them with two independent descriptions of the transition, the Ori--Thorne approximation and the helicoidal-drifting-sequence approximation, and we then treat the near-extremal regime, where radiation reaction decides the final spin.

\subsection{Ori-Thorne approximation}
Ori and Thorne (OT)~\cite{2000PhRvD..62l4022O} derived approximate equations of motion and semianalytic solutions for the transition from the adiabatic inspiral to the plunge. In that approximation, the angular momentum and energy radiated in GWs are evaluated at the ISCO, and the solution is matched to the adiabatic inspiral before the ISCO and to a geodesic plunge after it.

The particle's energy and angular momentum at horizon crossing are
\begin{subequations}
\begin{align}
    \tilde E_{\rm OT}
    &=\tilde E_{\rm ISCO}
    -\tilde\Omega_{\rm ISCO}(\kappa\tau_0T_{\rm plunge})q^{4/5},\\
    \tilde L_{\rm OT}
    &=\tilde L_{\rm ISCO}
    -(\kappa\tau_0T_{\rm plunge})q^{4/5},
\end{align}
\label{eq:SELOT}
\end{subequations}
where \(q=\mu/M\), \(T_{\rm plunge}=3.412\), \(\tau_0=(\alpha\beta\kappa)^{-1/5}\), and \(\tilde\Omega_{\rm ISCO}=1/(\rhat_{\rm ISCO}^{3/2}+\ahat)\). The auxiliary quantities are
\begin{subequations}
\begin{align}
    \kappa
    &=
    \frac{32}{5}
    \frac{1+\ahat/\rhat_{\rm ISCO}^{3/2}}
    {1-3/\rhat_{\rm ISCO}+2\ahat/\rhat_{\rm ISCO}^{3/2}}
    \tilde\Omega_{\rm ISCO}^{7/3}\dot{\cal E}_{\rm ISCO},\\
    \alpha
    &=
    \frac{3}{\rhat_{\rm ISCO}^{6}}
    \bigl\{\rhat_{\rm ISCO}^{2}
    +2[\ahat^2(\tilde E_{\rm ISCO}^2-1)-\tilde L_{\rm ISCO}^2]\rhat_{\rm ISCO}
    +10(\tilde L_{\rm ISCO}-\ahat\tilde E_{\rm ISCO})^2\bigr\},\\
    \beta
    &=
    \frac{2}{\rhat_{\rm ISCO}^{4}}
    \bigl\{
    (\tilde L_{\rm ISCO}
    -\ahat^2\tilde\Omega_{\rm ISCO}\tilde E_{\rm ISCO})\rhat_{\rm ISCO}
    -3(\tilde L_{\rm ISCO}-\ahat\tilde E_{\rm ISCO})
    (1-\ahat\tilde\Omega_{\rm ISCO})
    \bigr\}.
\end{align}
\label{eq:auxiliary}
\end{subequations}
Here \(\dot{\cal E}_{\rm ISCO}\) is the general-relativistic correction to the energy loss per unit \(\mu\) for a binary in a circular orbit of radius \(r_{\rm ISCO}\), normalized to quadrupolar point-particle emission~\cite{1963PhRv..131..435P,1964PhRv..136.1224P}; Ori and Thorne used the numerical values tabulated in Ref.~\cite{2000PhRvD..62l4021F}.

The corresponding irreducible-mass growth is
\begin{equation}
    \left(\frac{\mathrm{d}\Mirr}{\mathrm{d}M}\right)_{\rm OT}
    =
    \sqrt{\frac{\rhat_+}{2}}\,
    \frac{1-\Omega_+/\omega_{\rm OT}}{\sqrt{1-\ahat^2}},
    \qquad
    \omega_{\rm OT}=\frac{E_{\rm OT}}{L_{\rm OT}} .
    \label{eq:SdMirrdMOT}
\end{equation}
\begin{figure}[htbp]
    \centering
    \includegraphics[width=1.0\linewidth,clip]{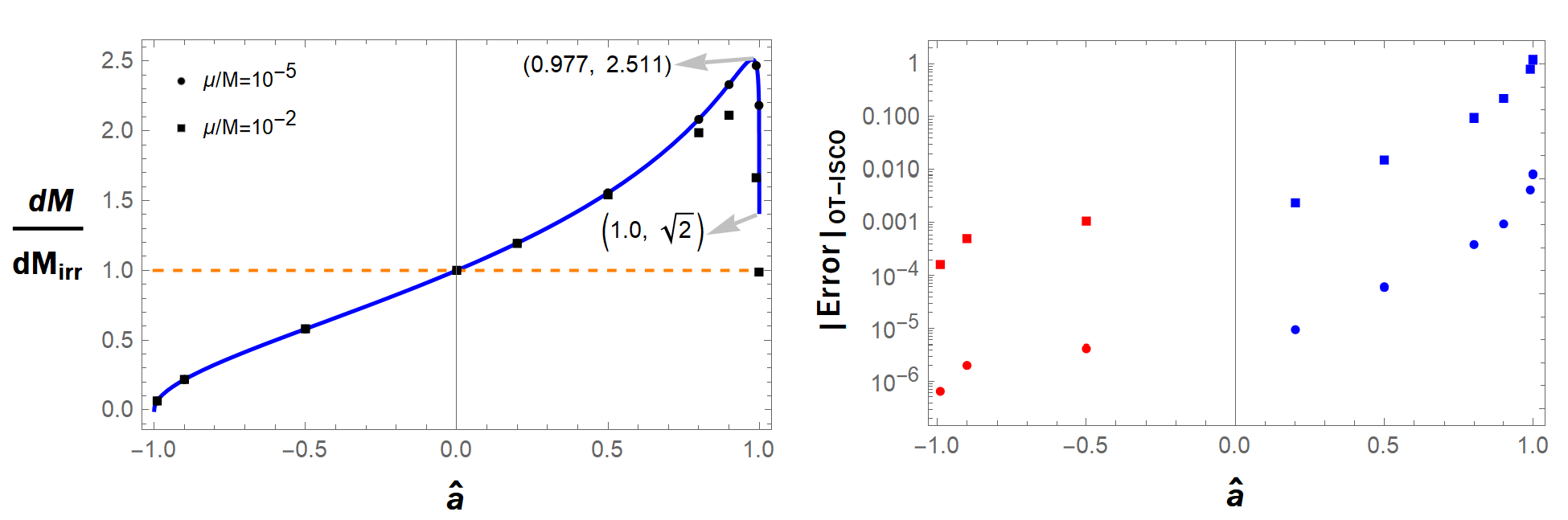}
    \caption{Comparison of \(\mathrm{d}\Mirr/\mathrm{d}M\) in the conservative and Ori-Thorne approximations for co-rotating (\(\ahat>0\)) and counter-rotating (\(\ahat<0\)) orbits. Dots correspond to \(q=10^{-5}\), and squares correspond to \(q=10^{-2}\). The right panel shows the absolute difference between the OT and conservative approximations; red indicates a positive difference and blue a negative one.}
    \label{fig:SOT}
\end{figure}
Fig.~\ref{fig:SOT} shows that the OT correction is positive for counter-rotating orbits and negative for co-rotating orbits, while it vanishes at \(\ahat=0\).

\subsection{Helicoidal-drifting-sequence approximation}
The helicoidal-drifting-sequence (HDS) approximation~\cite{2018ARep...62..940R} abandons the adiabatic approximation by accounting for radial momentum over the particle trajectory, including before the ISCO. Pure circular motion is retained only to compute energy and angular-momentum losses by GW radiation, using the Sasaki-Nakamura method~\cite{1982PThPh..67.1788S,1982PhLA...89...68S} to solve the Teukolsky radial equation~\cite{1972PhRvL..29.1114T,1973ApJ...185..635T,1974ApJ...193..443T}. The final plunge is then assumed geodesic from the ISCO radial distance.

The particle's energy and angular momentum at the horizon are
\begin{subequations}
\begin{align}
    \tilde E_{\rm HDS}
    &=\tilde E_{\rm ISCO}-|\Delta E|,\\
    \tilde L_{\rm HDS}
    &=\tilde L_{\rm ISCO}-|\Delta L|,
\end{align}
\label{eq:SELHDS}
\end{subequations}
where \(\Delta E<0\) and \(\Delta L<0\) measure deviations from pure circular motion due to GW radiation and radial drift. For fixed spin, the approximate scalings are \(\Delta E/\mu\propto q^{0.72}\) and \(\Delta L/(\mu M)\propto q^{0.81}\)~\cite{2018ARep...62..940R}, rather than the \(q^{4/5}\) scaling of Eq.~\eqref{eq:SELOT}. The HDS irreducible-mass growth is
\begin{equation}
    \left(\frac{\mathrm{d}\Mirr}{\mathrm{d}M}\right)_{\rm HDS}
    =
    \sqrt{\frac{\rhat_+}{2}}\,
    \frac{1-\Omega_+/\omega_{\rm HDS}}{\sqrt{1-\ahat^2}},
    \qquad
    \omega_{\rm HDS}=\frac{E_{\rm HDS}}{L_{\rm HDS}} .
    \label{eq:SdMirrdMHDS}
\end{equation}
\begin{figure}[htbp]
    \centering
    \includegraphics[width=1.0\linewidth,clip]{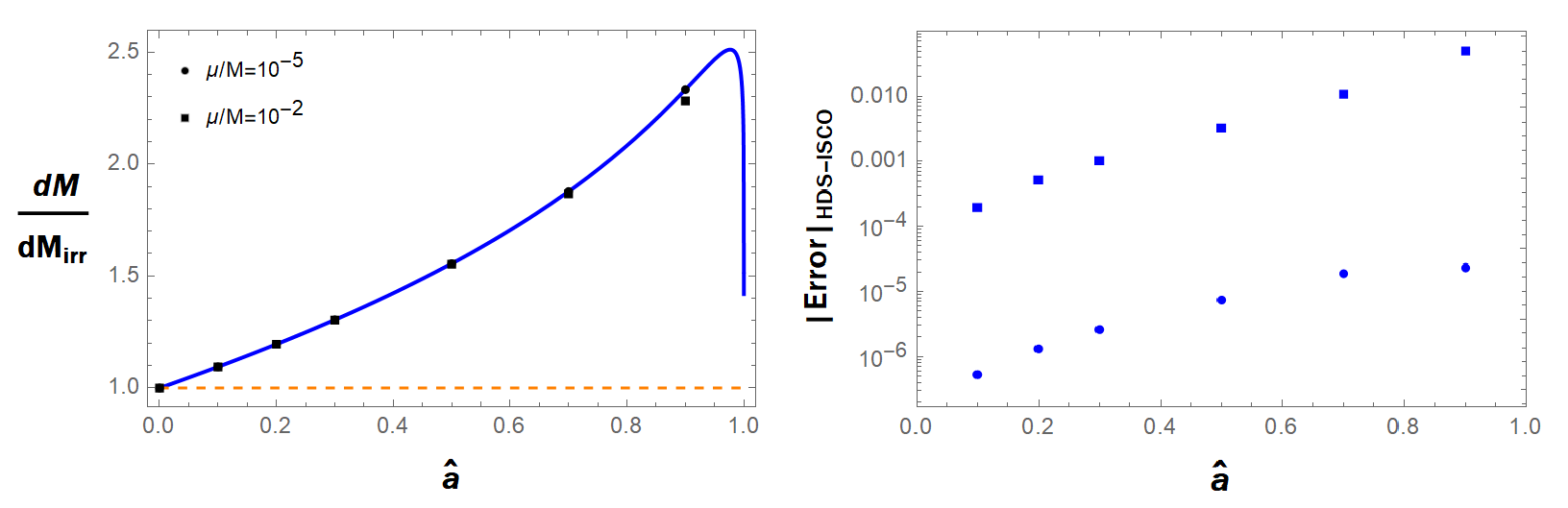}
    \caption{Comparison of \(\mathrm{d}\Mirr/\mathrm{d}M\) in the conservative and HDS approximations for co-rotating orbits. Dots correspond to \(q=10^{-5}\), and squares correspond to \(q=10^{-2}\). The right panel shows the absolute difference between the HDS and conservative approximations; for \(\ahat>0\) the difference is negative.}
    \label{fig:SHDS}
\end{figure}
As shown in Fig.~\ref{fig:SHDS}, the HDS approximation has smaller corrections to the conservative approximation and is more accurate than the OT method. 

\subsection{Energy bookkeeping for EMRIs}
\label{sec:emribook}
With the energy and the angular momentum of the body at the horizon known, the three channels follow as in section~\ref{sec:channels}. The BH mass increases by $\tilde E_{\rm HDS}\,\mu$, the energy radiated in GWs during the inspiral and the transition is $\Erad=(1-\tilde E_{\rm HDS})\,\mu$, the irreducible mass increases according to Eq.~\eqref{eq:SdMirrdMHDS}, and the rotational energy gained is the difference between the first and the third of these quantities. Table~\ref{tab:dEraddErot} compares the resulting ratio $\mathrm{d}\Erad/\mathrm{d}\Erot$ with the conservative one for prograde orbits.
\begin{table}[htbp]
\caption{Ratio of the radiated energy to the rotational energy gained, $\mathrm{d}\Erad/\mathrm{d}\Erot$, for prograde orbits at selected BH spins. The first row is the conservative result of Eq.~\eqref{eq:ratioacc}; the other two rows are obtained in the HDS approximation for EMRIs with the mass ratios indicated.}
\label{tab:dEraddErot}
\centering
\begin{tabular}{lcccccc}
\hline\hline
Case & $\ahat=0.1$ & $\ahat=0.3$ & $\ahat=0.5$ & $\ahat=0.7$ & $\ahat=0.9$ & $\ahat=0.99$\\
\hline
Conservative & 0.747102 & 0.319316 & 0.250443 & 0.247277 & 0.322922 & 0.602493\\
$q=10^{-5}$ & 0.747157 & 0.319345 & 0.250473 & 0.247320 & 0.323015 & 0.602601\\
$q=10^{-2}$ & 0.755862 & 0.324058 & 0.255487 & 0.254745 & 0.341903 & 0.671086\\
\hline\hline
\end{tabular}
\end{table}
Radiation reaction raises the ratio at every spin, as expected: the body radiates more and delivers less angular momentum than in the conservative limit. The effect is very small for $q=10^{-5}$, where it changes the fourth or fifth significant digit. For $q=10^{-2}$ it amounts to about $1\%$ at $\ahat=0.1$, $6\%$ at $\ahat=0.9$ and $11\%$ at $\ahat=0.99$. In all the cases of Table~\ref{tab:dEraddErot} the ratio stays below unity. For prograde EMRIs onto a BH whose spin is not close to the saturation value discussed next, the energy radiated in GWs is therefore smaller than the rotational energy that the BH gains, and the conclusion reached for conservative accretion carries over.

\subsection{Near-extremal EMRI saturation}
Near extremality, the numerical HDS flux calculation becomes delicate because the transition region approaches the event horizon. We therefore use the analytic near-horizon flux formula of Ref.~\cite{2020PhRvD.101f4026B},
\begin{equation}
    \frac{\mathrm{d}\tilde E_{\rm GW}}{\mathrm{d}\tilde t}
    \approx
    q\,\tilde C_\infty
    \frac{r-r_+}{r_+},
    \qquad
    \tilde C_\infty=-0.133 ,
    \label{eq:SGWflux}
\end{equation}
where the first \(|m|\leq l=30\) modes are summed. Since the goal is the feedback of EMRIs that remove energy and angular momentum from the system, we include only the flux propagated to infinity.

\begin{figure}[htbp]
    \centering
    \includegraphics[width=0.82\linewidth,clip]{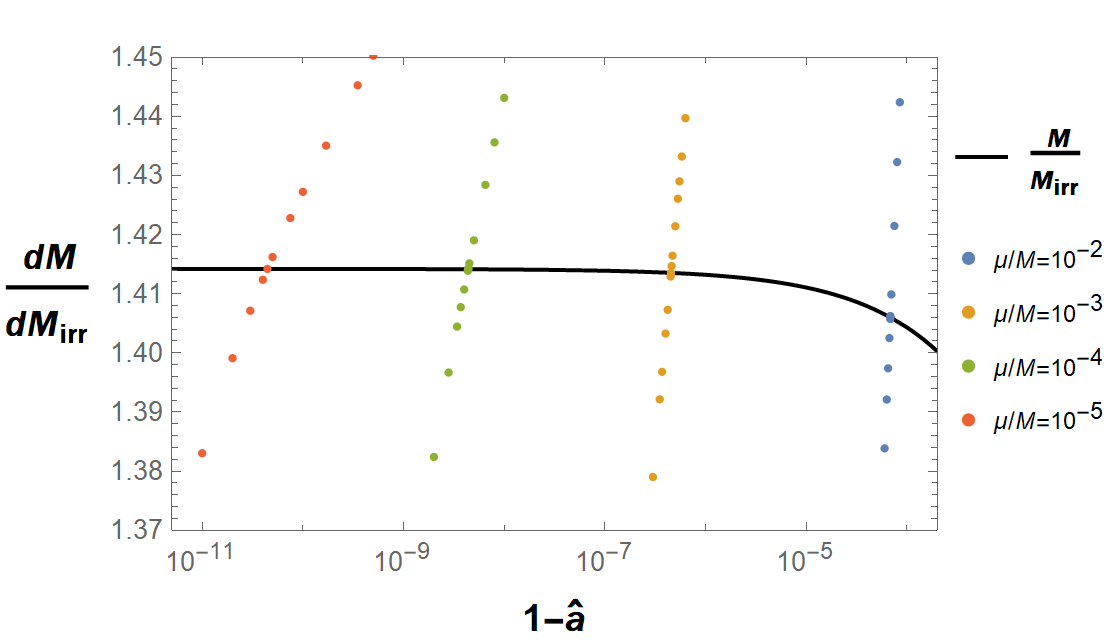}
    \caption{The values of $\frac{{\rm d}M}{{\rm d}M_{\rm irr}}$ following EMRI capture in the near-extremal $\hat{a}$ regime for different mass ratios (dots), compared with $\frac{M}{M_{\rm irr}}$ (curve). Their intersections give the stable spin values listed in Table~\ref{tab:Sstable}.}
    \label{fig:SHDSextreme}
\end{figure}

In the near-extremal spin regime, GW losses prevent the BH from reaching exact extremality, following the same philosophy as Thorne's thin-disk accretion analysis~\cite{1974ApJ...191..507T}, but considering GW emission instead of photon radiation. Following the criterion of section~\ref{sec:spinrule}, we compare \( {\rm d}M/{\rm d}M_{\rm irr} \) with \( M/M_{\rm irr} \) for massive particles prograde falling into a BH with different mass ratios, as shown in Fig.~\ref{fig:SHDSextreme}. Their intersection corresponds to the stable spin parameter. Table~\ref{tab:Sstable} gives the resulting stable spins. The stable spin parameter is well described by the analytic formula,
\begin{equation}\label{eq:astable}
\sqrt{1-\hat{a}_{\rm stable}^2}=1.26\times q^{1.03},
\end{equation}
for mass ratios below \(0.01\). 

After reaching \(\hat{a}_{\rm stable}\), the BH enters self-similar growth if the mass ratio of the inspiraling particles remains fixed. If a series of EMRIs with random mass ratios occurs, the BH spin fluctuates around the stable value but never reaches extremality. The corresponding saturation spin is even closer to extremality than the photon-limited value, \(a\simeq0.998\), obtained by Thorne for thin-disk accretion. Even for a mass ratio of \(0.01\), our value of \(1-\hat{a}_{\rm stable}\) is approximately one order of magnitude smaller than Thorne's result. Furthermore, our quantitative results align with the predicted order of magnitude for the maximum attainable spin given by Ref.\cite{2020CQGra..37i5013C}, expressed as $\sqrt{1-\hat{a}^2} \sim q$. 
\begin{table}[h]
\caption{Stable spin values for EMRI growth. The fit \(\sqrt{1-\hat{a}_{\rm stable}^2}=1.26\times q^{1.03}\) is accurate to within \(8\%\) for \(q\leq10^{-2}\).}
\label{tab:Sstable}
\centering
\begin{tabular}{ccccc}
\hline\hline
\(q=\mu/M\) & \(10^{-2}\) & \(10^{-3}\) & \(10^{-4}\) & \(10^{-5}\)\\
\hline
\(\ahat_{\rm stable}\)
& \(1-6.84\times10^{-5}\)
& \(1-4.53\times10^{-7}\)
& \(1-4.38\times10^{-9}\)
& \(1-4.44\times10^{-11}\) \\
\hline\hline
\end{tabular}
\end{table}

\section{Diagnostics of comparable-mass binary BH mergers}
\label{sec:merger}
When the two masses are comparable neither body can be treated as a test particle, and there is no infinitesimal step to which Eq.~\eqref{eq:SdMirr} could be applied. The bookkeeping is then done between the initial and the final state. The initial state consists of two BHs of masses $M_1$ and $M_2$ at large separation, and the final state is a single Kerr BH of mass $M_{\rm f}$ and dimensionless spin $\ahat_{\rm f}$, which we take from numerical relativity. In this section the mass ratio is $q\equiv M_2/M_1\leq1$.

\subsection{Energy bookkeeping in binary merger}
\label{sec:budget}
Analogous to accretion, the binary merger process partitions the mass--energy into the following three components:
\begin{equation} 
\begin{aligned} 
 E_{\rm rot,f} &= M_{\rm f}-M_{\rm irr,f}, \\ \Erad &= M_1+M_2-M_{\rm f}, \\ M_{\rm irr,f} &= M_{\rm f}\sqrt{\frac{1+\sqrt{1-\ahat_{\rm f}^2}}{2}} . 
\end{aligned} \label{eq:binarybudget} 
\end{equation}
These three quantities add up to the initial mass, $M_1+M_2=\Erad+E_{\rm rot,f}+M_{\rm irr,f}$, in direct analogy with the partition of the accreted rest mass in Eq.~\eqref{eq:dErot}. If the progenitors do not rotate, the whole of $E_{\rm rot,f}$ has been gained in the merger; if they rotate, part of it was already present, and we treat that case in section~\ref{sec:spinning}.

The first two of these energies have very different standing in the literature. The radiated energy $\Erad$ is the familiar one: it is the quantity that the detectors respond to, and it is quoted for every observed merger. The rotational energy of the remnant, $E_{\rm rot,f}$, is seldom evaluated, although it follows from the same two measured numbers, the final mass and the final spin. Which of the two is larger cannot be guessed in advance. Both amount to a few per cent of the total mass, and they depend on the mass ratio in different ways: $\Erad$ is set by the binding energy lost before the plunge, whereas $E_{\rm rot,f}$ is set by the orbital angular momentum that survives in the remnant and enters through the nonlinear Kerr mass formula. We therefore compare them directly through their ratio,
\begin{equation}
    R\equiv\frac{\Erad}{E_{\rm rot,f}}=\frac{M_1+M_2-M_{\rm f}}{M_{\rm f}-M_{\rm irr,f}} ,
    \label{eq:Rdef}
\end{equation}
which is the diagnostic used in the rest of this section; its meaning is discussed further in section~\ref{sec:discussion}.

The further bookkeeping of $E_{\rm rad}$ warrants clarification. In general, $E_{\rm rad}$ may include the energy carried away by GWs, $E_{\rm GW}$, EM radiation, $E_{\rm EM}$, and the kinetic energy imparted to the remnant by the merger kick, $E_{\rm k}$, such that
\begin{equation}
    E_{\rm rad}=E_{\rm GW}+E_{\rm EM}+E_{\rm k}.
    \label{eq:Eradsplit}
\end{equation}
When binary BHs merge in a gaseous environment, such as an active galactic nucleus (AGN) disk, the gas can cause orbital decay \cite{Bartos:2016dgn,Stone:2016wzz}, with part of the released gravitational potential energy being converted into EM radiation. In addition, the kicked remnant BH may interact with the surrounding matter and gradually dissipate its kinetic energy, producing electromagnetically observable tails and shocks in the surrounding medium \cite{Lippai:2008fx,McKernan:2019hqs,Graham:2020gwr,vanDokkum:2023wed,Zhang:2025mci}. Meanwhile, the presence of gas surrounding the remnant BH can provide the conditions necessary for the extraction of its rotational energy, thereby powering a jet \cite{Tagawa:2023uqa,Zhang:2025mci}.

Even in the purely gravitational case, i.e., in the absence of gas surrounding the binary BHs, $E_{\rm rad}$ contains both $E_{\rm GW}$ and $E_{\rm k}$. Nevertheless, the resulting kinetic energy is much smaller than the GW energy, as linear momentum is radiated at lowest order through a quadrupole--octopole cooperative effect \cite{Bekenstein:1973zz}.

\begin{figure}[htbp]
    \centering
    \includegraphics[width=1.0\linewidth,clip]{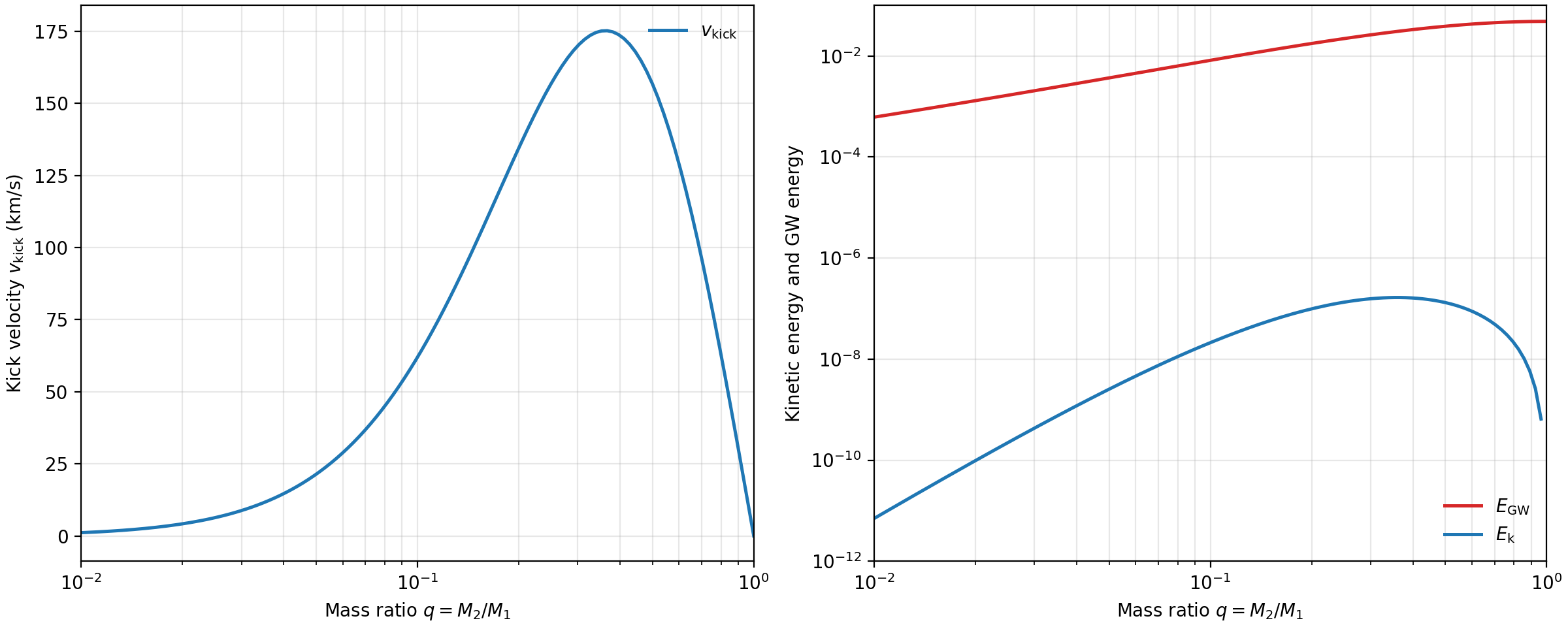}
    \caption{%
Nonspinning, quasicircular binary BH merger remnants as functions of the mass ratio $q = M_2/M_1 \in [0.01,1]$. The final mass $M_{\rm f}$ is taken from the IMRPhenomX (2017) remnant fit~\cite{lalsuite,2017PhRvD..95f4024J}, and the recoil from the NR-calibrated mass-asymmetry formula $v_{\rm kick} = A\,\nu^2\sqrt{1-4\nu}\,(1+B\nu)$, where $\nu=q/(1+q)^2$ is the symmetric mass ratio, with $A = 1.2\times10^{4}~{\rm km\,s^{-1}}$ and $B=-0.93$~\cite{Gonzalez:2006md}. \emph{Left:} recoil speed $v_{\rm kick}$, peaking at $175~{\rm km\,s^{-1}}$ at $q \simeq 0.36$. \emph{Right:} remnant kinetic energy $E_{\rm k} = \tfrac{1}{2}M_{\rm f} v_{\rm kick}^2$ and emitted GW energy $E_{\rm GW} = M_1+M_2-M_{\rm f}-E_{\rm k}$, both in units of $M_1+M_2$. The ratio $E_{\rm k}/E_{\rm GW}$ attains its maximum of $6.08\times10^{-6}$ at $q = 0.265$, so the recoil carries a negligible share of the radiated energy at every mass ratio. $E_{\rm k}$ vanishes identically at $q=1$ by symmetry and is omitted there on the logarithmic axis.%
}
    \label{fig:kick}
\end{figure}
Two representative cases are provided to illustrate this relation. First, a quantitative comparison between $E_{\rm GW}$ and $E_{\rm k}$ can be found in the right panel of Fig.~\ref{fig:kick} for nonspinning BHs undergoing a quasicircular merger. Second, even for the currently known binary BH configuration that produces the largest recoil, namely the hangup-kick configuration \cite{Lousto:2019lyf} with $M_1=M_2$ and $\ahat_1=\ahat_2=0.97$,
\begin{equation}
    v_{\rm kick}=4622~{\rm km\,s^{-1}},\qquad
    \frac{M_{\rm f}}{M_1+M_2}=0.9217,\qquad
    \ahat_{\rm f}=0.8461,
    \label{eq:hangupkick}
\end{equation}
the corresponding kinetic energy is
\begin{equation}
    E_{\rm k}=1.09\times10^{-4}\,(M_1+M_2),
\end{equation}
while
\begin{equation}
    E_{\rm GW}=E_{\rm rad}-E_{\rm k}=7.82\times10^{-2}\,(M_1+M_2).
\end{equation}
Thus, $E_{\rm k}$ remains more than two orders of magnitude smaller than $E_{\rm GW}$. What's more, the rotational energy stored in the remnant is
\begin{equation}
    E_{\rm rot}=1.15\times10^{-1}\,(M_1+M_2)>E_{\rm rad},
\end{equation}
indicating that, for the configuration producing the maximum recoil, the remnant also stores more rotational energy than the energy directly radiated during the merger. In fact, generally, after subtracting the kinetic energy imparted to the remnant by the merger kick, the parameter space in which the rotational energy stored in the remnant exceeds the directly radiated energy becomes even slightly broader.

Therefore, in the gas-free case considered in the following, EM radiation and kick-induced kinetic energy can be neglected relative to the GW energy, i.e.,
\begin{equation}
    E_{\rm rad}\approx E_{\rm GW}.
    \label{eq:EradEGW}
\end{equation}

\subsection{Nonspinning quasi-circular binaries}
\label{sec:nonspinning}
When dealing with binaries with comparable-mass components, the perturbative methods typically used for EMRIs are generally thought to break down. However, \cite{2018JCAP...02..030R} found that by adopting the HDS of a test particle as an effective body—essentially a Newtonian center-of-mass description—to model the merger of two BHs with comparable masses, the resulting GW waveform shows a surprisingly close agreement with numerical-relativity (NR) waveform templates. Specifically, if one adopts in the HDS treatment the same mass ratio as that used in the NR simulations, it is always possible to identify an effective spin of the Kerr BH in the HDS framework for which the waveforms from the two approaches are in excellent agreement. In this picture, the effective spin is proportional to the mass ratio, reaching zero only in the limiting case of a vanishing mass ratio. Nevertheless, despite the agreement in the waveforms, the mass of the newly formed BH in NR simulations is systematically smaller than that obtained from the HDS of the test particle \cite{2018JCAP...02..030R}. This may suggest the presence of additional gravitational radiation in the NR simulations, emitted after the passage of the particle over the ISCO. 

For binary mergers with comparable-mass components, we therefore use the LALSuite \texttt{lalsimulation} IMRPhenomX 2017 fits~\cite{lalsuite}, based on the nonprecessing NR remnant fitting framework of Jim\'enez-Forteza \textit{et al.}~\cite{2017PhRvD..95f4024J}. We focus on quasi-circular mergers of initially nonspinning Schwarzschild BHs and sample the mass ratio \(q=M_2/M_1\) from \(0.01\) to \(1\).
\begin{figure}[t]
    \centering
    \includegraphics[width=0.82\linewidth,clip]{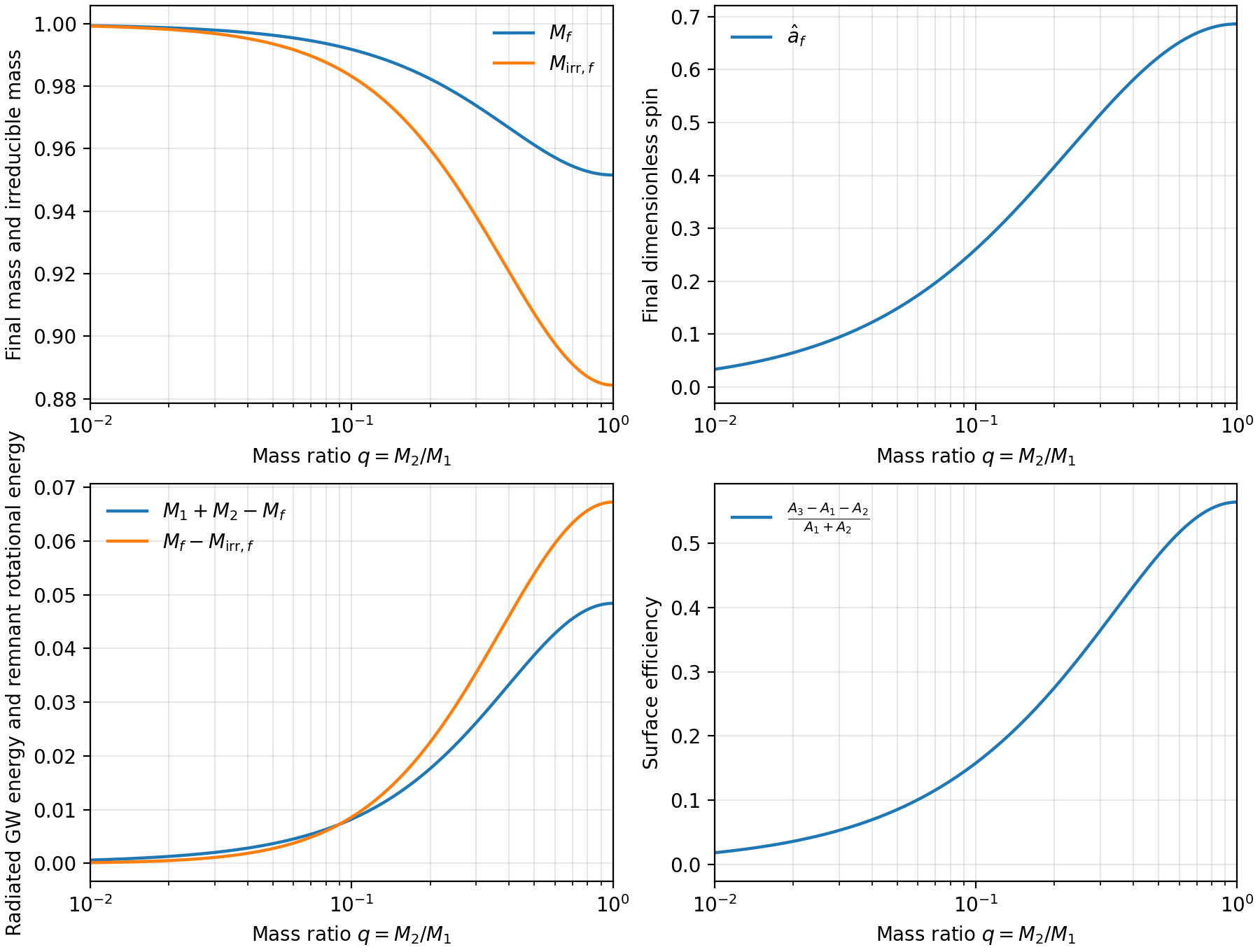}
    \caption{Remnant properties of comparable-mass binary BHs from quasi-circular mergers of initially nonspinning BHs. Panels show the final mass and irreducible mass, final dimensionless spin, radiated energy (which may be partly in GWs) and remnant rotational energy, and horizon-area increase efficiency. All masses are normalized to the total mass of the corresponding binary $M_1 + M_2$.}
    \label{fig:Sequalmass}
\end{figure}

Fig.~\ref{fig:Sequalmass} not only presents the remnant properties of quasi-circular mergers of initially Schwarzschild BHs, but also quantitatively evaluates the radiated GW energy and surface efficiency. The sum of irreducible masses can decrease because GWs remove energy, while the total horizon area, proportional to \(\Mirr^2\), increases in agreement with Hawking's area law~\cite{1971PhRvL..26.1344H}. The lower-left panel also shows the energy comparison: for comparable-mass nonspinning binaries, the rotational energy stored in the remnant is larger than the radiated energy.

For equal masses the remnant has $M_{\rm f}=0.952\,(M_1+M_2)$ and $\ahat_{\rm f}=0.686$, hence $M_{\rm irr,f}=0.884\,(M_1+M_2)$. The sum of the irreducible masses has decreased by more than $11\%$, while the horizon area, which is proportional to $M_{\rm irr,f}^2$ and has to be compared with $M_1^2+M_2^2$, has increased by $56\%$. The area law has recently been tested observationally with GW250114~\cite{2025PhRvL.135k1403A}.

The ratio $R$ of Eq.~\eqref{eq:Rdef} follows from the two curves in the lower-left panel of Fig.~\ref{fig:Sequalmass}. For an equal-mass binary the energy radiated is $0.0484\,(M_1+M_2)$ and the rotational energy of the remnant is $0.0672\,(M_1+M_2)$, so that $R=0.720$: although the merger radiates almost $5\%$ of the total mass in GWs, it leaves about $40\%$ more than that in the rotational reservoir of the remnant. The sum of the two, $0.116\,(M_1+M_2)$, is the largest energy that such a merger can ultimately release, Eq.~\eqref{eq:Emax} of section~\ref{sec:discussion}, and it is about $2.4$ times the energy carried by the GWs. The ratio is almost independent of the mass ratio for $q\gtrsim0.3$, with a shallow minimum $R=0.7187$ at $q\simeq0.5991$, and it remains below unity for
\begin{equation}
    q\gtrsim0.0894 .
    \label{eq:qrange}
\end{equation}
For more unequal masses the radiated energy is the larger of the two, and $R$ grows as $q^{-1}$. This behaviour is the test-particle limit of section~\ref{sec:accretion}. For $q\to0$ the small BH radiates $(1-2\sqrt2/3)\,q\,M_1$ before it reaches the ISCO of the large one and delivers the angular momentum $2\sqrt3\,q\,M_1^2$, so that $\ahat_{\rm f}\simeq2\sqrt3\,q$ and $E_{\rm rot,f}\simeq M_1\ahat_{\rm f}^2/8=3q^2M_1/2$. The ratio is then $R\simeq0.0381/q$. It diverges for $q\to0$ for the same reason for which $\mathrm{d}\Erad/\mathrm{d}\Erot$ diverges for accretion onto a Schwarzschild BH: the radiated energy is of first order in the captured mass, whereas the rotational energy of an initially nonrotating BH is of second order.

The near constancy of $R$ at comparable masses has a simple origin. In terms of the symmetric mass ratio $\nu=q/(1+q)^2$ and of the total mass $M=M_1+M_2$, the limit above reads $\Erad\simeq(1-2\sqrt2/3)\,\nu M$ and $E_{\rm rot,f}\simeq3\nu^2M/2$, so that $R\propto1/\nu$. At comparable masses a second contribution to the radiation takes over. The plunge, the merger and the ringdown radiate an energy that is quadratic in the mass of the lighter body, about $0.5\,\nu^2M$ in the test-particle limit~\cite{Nagar:2006xv,Bernuzzi:2010ty}, and for equal masses this is about $70\%$ of the total. The radiated and the stored energy are then of the same order in $\nu$, and their ratio no longer depends on it at leading order. A simple estimate confirms this. Taking $\Erad/M=(1-2\sqrt2/3)\,\nu+0.5\,\nu^2$, and the spin of the remnant from the condition $\ahat_{\rm f}=\nu\,\tilde L_{\rm ISCO}(\ahat_{\rm f})$, in which the binary delivers the angular momentum of a particle at the ISCO of the remnant~\cite{Buonanno:2007sv}, Eq.~\eqref{eq:Rdef} gives $R=0.73$ for $q=1$ and agrees with the values of Fig.~\ref{fig:Sequalmass} to within $4\%$ for all $q\geq0.05$, including the shallow minimum. The dependence on $q$ is weakened further because $\nu$ is stationary at $q=1$: it changes only from $0.18$ to $0.25$ between $q=0.3$ and $q=1$.

\subsection{Eccentric binaries}
\begin{figure}[t]
    \centering
    \includegraphics[width=0.9\linewidth,clip]{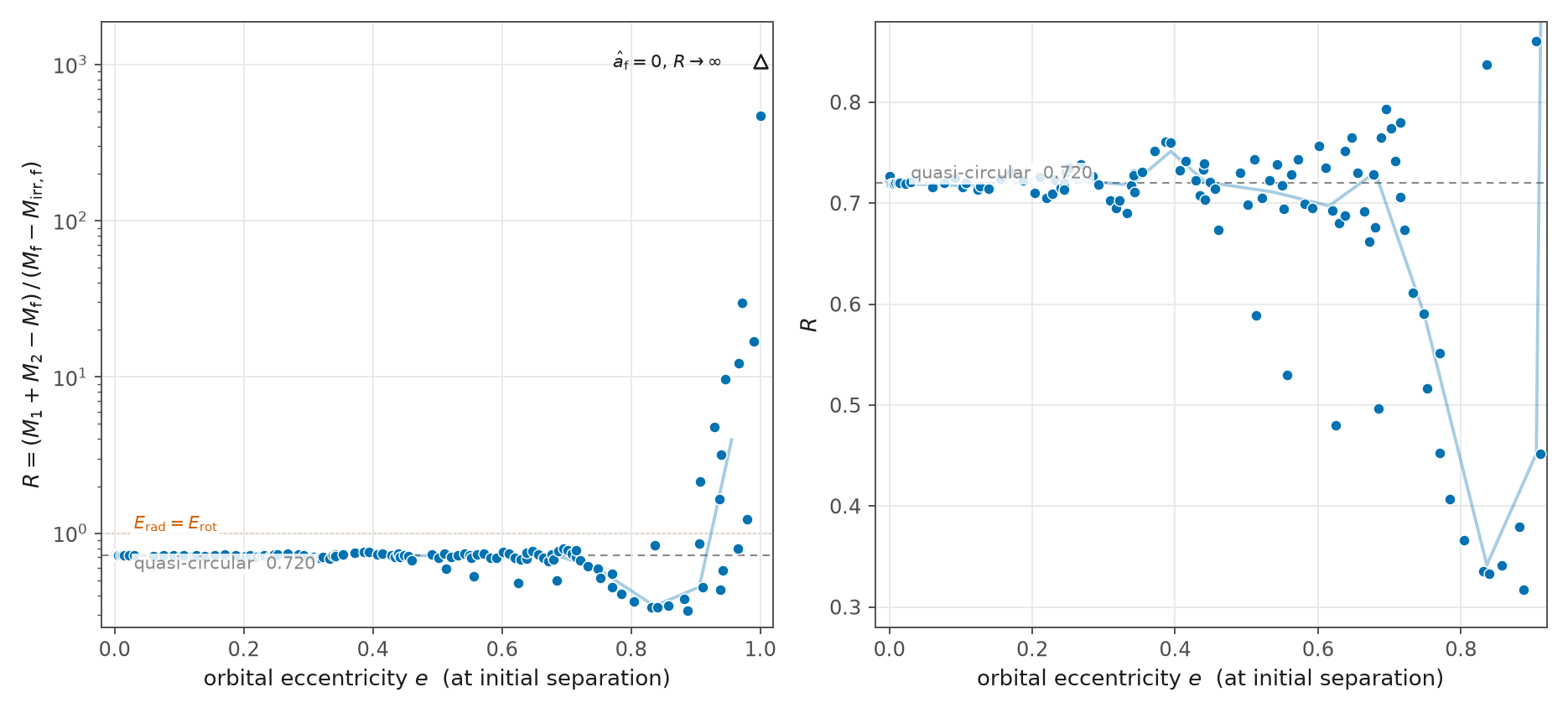}
    \caption{Ratio of radiated energy to the rotational energy stored in the remnant for eccentric binary BH mergers. The ratio $R = (M_1 + M_2 - M_{\rm f})/(M_{\rm f} - M_{\rm irr,f}) = E_{\rm rad}/E_{\rm rot,f}$ is shown for the 128 equal-mass, non-spinning RIT simulations. Left: full eccentricity range on a logarithmic ordinate. Right: linear-scale zoom on $e \leq 0.9$. The dashed grey line is the quasi-circular value $R = 0.0484/0.0672 = 0.720$; the dotted line marks $R = 1$, where the binary radiates exactly as much energy as the remnant retains in rotation; pale solid lines are binned medians.}
    \label{fig:ecc}
\end{figure}
For eccentric binary BH mergers, we use the public RIT Catalog of binary BH simulations (Release 5)~\cite{2026arXiv260610104F, 2022PhRvD.105l4010H, 2017CQGra..34v4001H}, which provides, for each simulation, the initial binary configuration together with the remnant mass, spin, and recoil obtained from isolated-horizon diagnostics. From the full catalog we select the simulations with mass ratio $q = M_2/M_1 = 1$ and all six dimensionless spin components equal to zero — i.e. two Schwarzschild BHs — retaining 128 runs whose tabulated eccentricity spans $0 \leq e \leq 1$, where $e$ is defined at the initial separation and $e = 1$ denotes a head-on collision. The runs cover initial coordinate separations from $5.6 M$ to $35 M$ and grid resolutions n100 to n144, listed per simulation in the online table;\footnote{\url{https://ccrg.rit.edu/~RITCatalog/}} no resolution filtering or averaging is applied, so the point-to-point scatter includes the residual discretisation error.

The energy bookkeeping results for eccentric binary BH mergers are shown in Fig.~\ref{fig:ecc}. For $e\leq0.5$ all the runs have $R$ between $0.67$ and $0.76$, close to the quasi-circular value, so that the remnant retains roughly 40\% more rotational energy than the merger radiated in GWs. Up to $e\simeq0.75$ this remains true for nine runs out of ten; the lowest values, $R\approx0.48$--$0.59$, belong to runs that start at the small separation of $11.4\,M$. The ratio dips to $R \approx 0.32$--$0.38$ near $e \approx 0.8$--$0.9$, where $E_{\rm rad}$ has already fallen steeply while $\ahat_{\rm f}$ is still $0.5$--$0.7$. In the head-on limit $\ahat_{\rm f} = 0$ exactly, so $E_{\rm rot} \to 0$ at finite $E_{\rm rad}$ and $R$ diverges; the two runs with $\ahat_{\rm f} = 0$ are marked as open triangles at the top of the left panel rather than omitted. Note that for $e \gtrsim 0.9$ the small denominator amplifies the four-digit precision of the tabulated $M_{\rm f}$ and $\ahat_{\rm f}$, so individual large values of $R$ in that region should not be read as precise.

The scatter at fixed eccentricity has a physical origin: the outcome is controlled by the angular momentum of the binary rather than by $e$ itself. A binary with enough angular momentum inspirals before it plunges, radiates the excess on the way, and reaches the plunge in a state that no longer depends on its initial orbit. The 67 runs with an initial ADM angular momentum above $0.93\,M^2$ all have $R$ between $0.68$ and $0.77$, whatever their initial separation and eccentricity. With less angular momentum the binary plunges directly, and the remnant then depends on the initial separation and on the orbital phase at the plunge as well as on $e$. The trend at high eccentricity is fixed by the head-on limit: two Schwarzschild BHs that collide head-on radiate GWs~\cite{1993PhRvL..71.2851A} but carry no orbital angular momentum, and they leave a nonrotating remnant with an empty reservoir. In summary, for all the equal-mass nonspinning simulations with $e<0.9$ the rotational energy of the remnant exceeds the radiated energy, and the relation is reversed only for the nearly radial encounters with $e>0.9$.

\subsection{Spinning binaries}
\label{sec:spinning}
\begin{figure}[t]
    \centering
    \includegraphics[width=1.0\linewidth,clip]{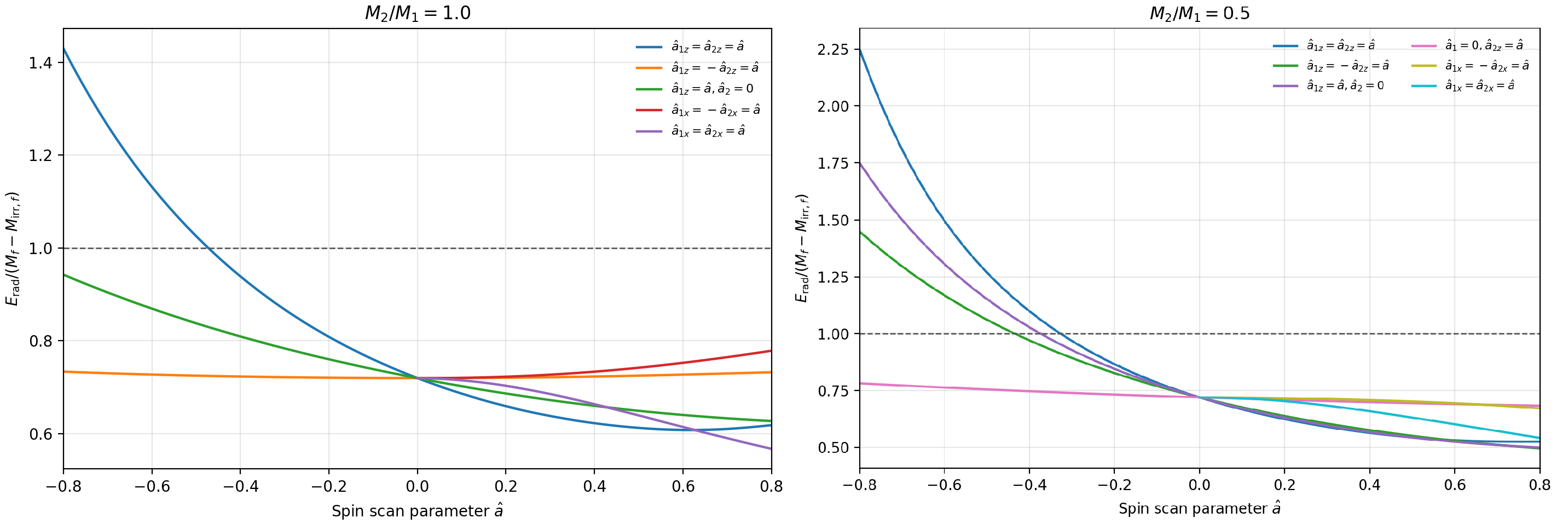}
    \caption{Ratio of the radiated energy to the rotational energy of the remnant, $E_{\rm rad}/E_{\rm rot,f}$, as a function of the dimensionless spin parameter $\hat{a}$, for mass ratios $M_2/M_1=1$ (left) and $M_2/M_1=0.5$ (right). The different curves represent the component-spin configurations specified in the legends. The horizontal dashed line marks $E_{\rm rad}=E_{\rm rot,f}$.}
    \label{fig:spin}
\end{figure}
\begin{figure}[t]
    \centering
    \includegraphics[width=1.0\linewidth,clip]{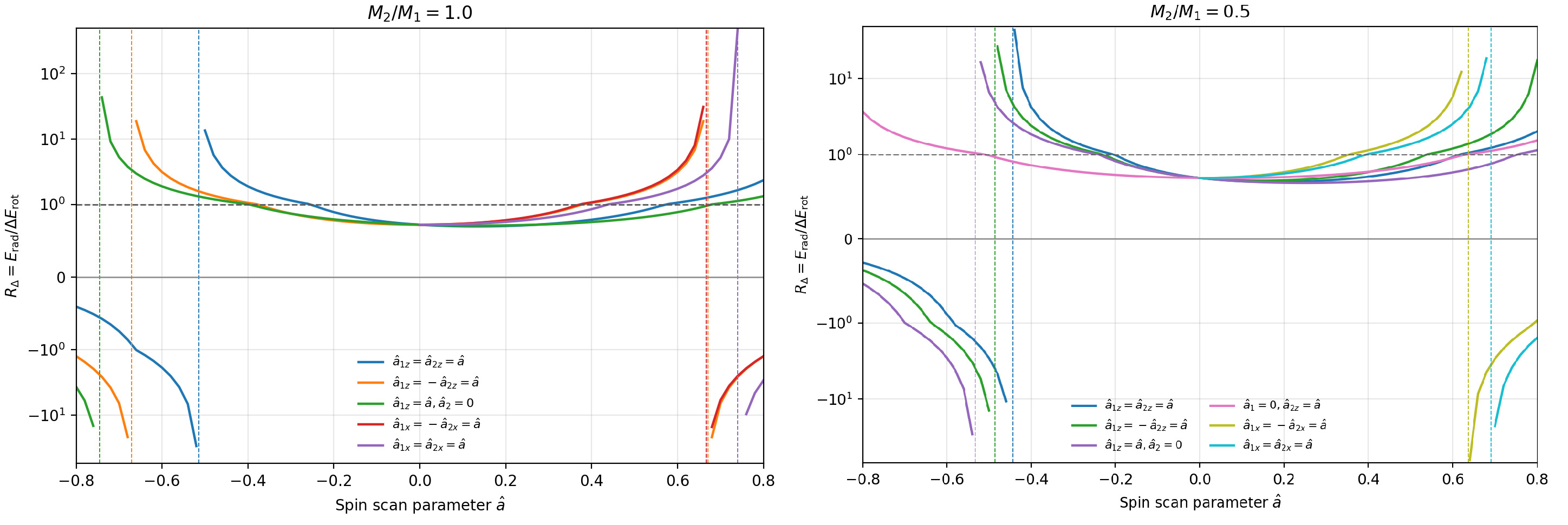}
    \caption{Ratio $R_{\Delta}\equiv E_{\rm rad}/\Delta E_{\rm rot}$ as a function of the dimensionless spin parameter $\hat{a}$ for $M_2/M_1=1$ (left) and $0.5$ (right). The curves denote the component-spin configurations specified in the legends. The horizontal dashed line marks $R_{\Delta}=1$; the thin vertical dashed lines mark $\Delta E_{\rm rot}=0$, where $R_{\Delta}$ diverges and changes sign. The vertical axis uses a symmetric logarithmic scale.}
    \label{fig:deltaspin}
\end{figure}
When component spins are included, we compute the remnant mass and spin using the \texttt{NRSur7dq4Remnant} surrogate implemented in
\texttt{surfinBH} \cite{2019PhRvR...1c3015V,2019PhRvL.122a1101V}. We show mass ratios $M_2/M_1=1.0$ and $M_2/M_1=0.5$, and dimensionless component-spin magnitudes $|\hat{\boldsymbol{a}}_{1,2}|\leq 0.8$,
thereby remaining within the model's calibration domain while still providing sufficient coverage to track energy bookkeeping trends. The surrogate was trained on numerical-relativity simulations and incorporates perturbative information in the extreme-mass-ratio limit.

In the case of spinning binaries, a distinction should be made between the \textit{rotational energy of the remnant} BH and the \textit{net rotational energy gain} through the merger; these two quantities coincide only when both progenitor BHs are nonspinning. Considering the rotational energy of the remnant, different spin configurations and the corresponding quantitative results are shown in Fig.~\ref{fig:spin}. For a mass ratio of $M_2/M_1=1.0$, except for high-spin ($\hat{a}\gtrsim0.5$) binaries with both spins anti-aligned with the orbital angular momentum, all other cases satisfy the relation that the stored rotational energy is larger than the radiated energy. Small spins change $R$ little, because an aligned spin raises both the radiated energy, through the longer inspiral, and the spin of the remnant: for equal aligned spins of $0.1$ the ratio decreases by only about $5\%$. For a mass ratio of $M_2/M_1=0.5$, since the primary BH dominates, once the primary BH spin is anti-aligned with the orbital angular momentum, even if the secondary BH has an aligned spin with the orbital angular momentum, the radiated energy can exceed the stored rotational energy in the remnant when $\hat{a}\gtrsim0.4$.

For the net rotational energy gain, defined as the difference between the rotational energy of the remnant and the total rotational energy of the initial BHs,
\begin{equation}
\Delta E_{\rm rot}
=
E_{\rm rot,f}-E_{\rm rot,1}-E_{\rm rot,2}=(M_{\rm f}-M_{\rm irr,f})-(M_{\rm 1}-M_{\rm irr,1})-(M_{\rm 2}-M_{\rm irr,2}).
\label{eq:netgain}
\end{equation}
The results are shown in Fig.~\ref{fig:deltaspin}.
$\Delta E_{\rm rot}$ can be either larger or smaller than the radiated energy $E_{\rm rad}$, and the total rotational energy can even decrease during the merger ($\Delta E_{\rm rot}<0$). Typically, binary BHs with low-to-moderate spins experience a net increase in rotational energy. A condition of $\Delta E_{\rm rot}>E_{\rm rad}$ generally requires binaries with initially small spins (i.e., $\hat{a}\lesssim 0.2$). 

\subsection{Comparison with observed mergers}
\label{sec:lvk}
The binary BH mergers detected by the LIGO--Virgo--KAGRA (LVK) Collaboration allow a direct check of these results. We use the cumulative catalogs GWTC-1~\cite{2019PhRvX...9c1040A}, GWTC-2.1~\cite{2024PhRvD.109b2001A}, GWTC-3~\cite{2023PhRvX..13d1039A}, GWTC-4.0~\cite{2026ApJ..1004L..22A} and GWTC-5.0~\cite{2026arXiv260527225T}, which cover the first three observing runs and the first two parts of the fourth one (O4a and O4b), as distributed by the Gravitational Wave Open Science Center;\footnote{\url{https://gwosc.org}} for O4a we take the source parameters from the updated GWTC-4.1 data release. Together these catalogs list 391 candidates with a probability of astrophysical origin $p_{\rm astro}\geq0.5$.

The diagnostic requires the source-frame masses of the two components and the mass and spin of the remnant, and our sample is defined by the availability of these quantities, not by the value of the diagnostic. Parameter-estimation results have been released for 282 of the candidates; the other 109 are candidates of lower significance from O4a and O4b for which the catalogs give detection information only, and they cannot be included. We then remove the nine systems that are not, or may not be, binary BHs: the seven events of the first three observing runs whose secondary has a median mass below $3\,M_\odot$, and the two neutron-star--BH candidates of O4a. This leaves 273 binary BH mergers, 83 from the first three observing runs, 86 from O4a and 104 from O4b. For each of them we take the posterior samples of the public parameter-estimation release, from the analysis on which the catalog values are based, compute $\Erad$, $E_{\rm rot,f}$ and the ratio $R$ of Eq.~\eqref{eq:Rdef} for every sample, using Eq.~\eqref{eq:binarybudget}, and quote the median and the 90\% interval between the 5th and the 95th percentile. The correlations between the masses and the spin of the remnant are retained in this way. The resulting table is available at Ref.~\cite{MyResource2026}.

\begin{figure}[htbp]
    \centering
    \includegraphics[width=1.0\linewidth,clip]{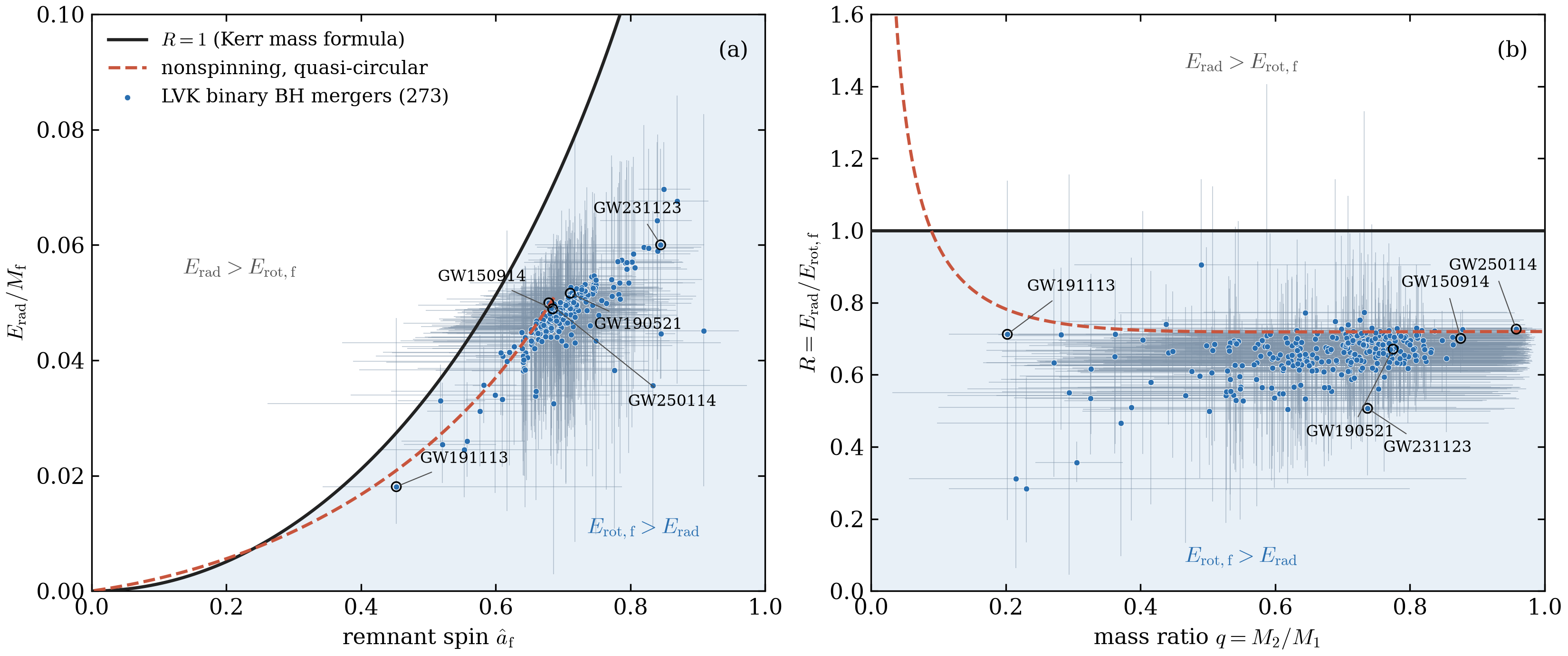}
    \caption{The 273 binary BH mergers of the LVK catalogs compared with the energy bookkeeping relation. Points are posterior medians and bars are 90\% credible intervals, both computed sample by sample from the public parameter-estimation releases. Left panel: radiated energy in units of the remnant mass against the spin of the remnant. The solid curve is $R=1$, fixed by the Kerr mass formula; below it (shaded) the remnant holds more rotational energy than the merger radiated. The dashed curve is the track of nonspinning quasi-circular binaries, parametrized by the mass ratio, from the fits used in section~\ref{sec:nonspinning}. Right panel: the ratio $R$ of Eq.~\eqref{eq:Rdef} against the mass ratio $q=M_2/M_1$, with the same nonspinning prediction (dashed) and $R=1$ (solid). Selected events are labelled.}
    \label{fig:lvk}
\end{figure}

The result is shown in Fig.~\ref{fig:lvk}. The left panel uses the two dimensionless quantities that the diagnostic depends on, the spin of the remnant and the radiated energy in units of the remnant mass. In this plane the condition $R=1$ is the curve $\Erad/M_{\rm f}=1-[(1+\sqrt{1-\ahat_{\rm f}^2})/2]^{1/2}$, which follows from the Kerr mass formula alone, and all the events lie below it. Neither the Kerr geometry nor the dynamics of mergers requires this. The region above the curve, where $R>1$, is allowed, and it is reached by binaries of small mass ratio, whose nonspinning track crosses the curve at $q\simeq0.089$, and by binaries with large spins anti-aligned with the orbital angular momentum (section~\ref{sec:spinning}). The observed mergers nevertheless occupy a narrow band well below the curve: the posterior medians of $R$ lie between $0.54$ and $0.72$ for 90\% of the events. They cluster around the comparable-mass end of the track of nonspinning quasi-circular binaries of section~\ref{sec:nonspinning}, as expected for a population with comparable masses and small effective spins. The right panel shows $R$ against the mass ratio.

The posterior median of $R$ is below unity for all 273 events. Its median over the sample is $0.66$, and its largest value, $0.90^{+0.24}_{-0.28}$, belongs to GW241110\_124123, an event for which a large primary spin anti-aligned with the orbital angular momentum has been reported~\cite{LIGOScientific:2025brd}; this is the configuration in which section~\ref{sec:spinning} predicts the largest $R$. This agrees with the results of the previous sections, since comparable masses are typical of the detected population and large anti-aligned spins, which would be needed to reverse the relation, are not. The 90\% interval lies entirely below unity for 261 events. For the other twelve it extends above unity, but $R>1$ is not favoured in any of them: the fraction of the posterior with $R<1$ is at least $0.74$ for every event and exceeds $0.9$ for 270 of them, and no event has a 90\% interval that lies entirely above unity. Two limitations remain. The check is restricted to the events with released source parameters, which are the more significant ones. And the intervals are those of one waveform analysis per event; they do not include the differences between waveform models, and for the events to which the LVK Collaboration has devoted a dedicated paper they come from the catalog samples and not from the analyses of those papers.

The net gain $\Delta E_{\rm rot}$ is much harder to constrain, because it requires the spins of the two progenitors. These enter the inspiral waveform only beyond the leading post-Newtonian order and are poorly measured for most events. Up to now, only two exceptional events are informative for constraining the net rotational energy relation. GW231123~\cite{2025ApJ...993L..25A} has unusually large inferred component spins, although with substantial waveform-systematic uncertainty; for it $\Erad/\Delta E_{\rm rot}<0$, which means that the total rotational energy decreased in the merger. GW250114~\cite{2025PhRvL.135k1403A}, observed with a signal-to-noise ratio of about $80$, has component spins bounded by $\ahat_{1,2}\leq0.26$. It satisfies both $\Erad/E_{\rm rot,f}<1$ and $\Erad/\Delta E_{\rm rot}<1$, and it is therefore a clear case in which the net rotational energy gained in the merger exceeds the energy radiated. Future detectors such as the Einstein Telescope (ET)~\cite{Punturo:2010zz} or Cosmic Explorer (CE)~\cite{Reitze:2019iox} could enable more precise pre-merger spin measurements and test the net rotational energy relation.

\section{Discussion}
\label{sec:discussion}
\subsection{A common pattern from accretion to mergers}
The quantity compared throughout this paper is the ratio of the energy radiated in a growth process to the rotational energy that the process stores in the BH: $R$ of Eq.~\eqref{eq:Rdef} for a merger, and $\mathrm{d}\Erad/\mathrm{d}\Erot$ of Eq.~\eqref{eq:ratioacc}, or its integrated value, Eq.~\eqref{eq:ratiofinite}, for accretion. This single number has two practical uses. First, it converts the radiated energy, which is the quantity that is observed, into the energy that the process has put in store,
\begin{equation}
    E_{\rm rot,f}=\frac{\Erad}{R} .
    \label{eq:ErotfromR}
\end{equation}
Second, it gives the largest energy that the process and all later processes acting on the BH can ever deliver to the outside,
\begin{equation}
    E_{\rm max}=\Erad+E_{\rm rot,f}=\left(1+\frac{1}{R}\right)\Erad ,
    \label{eq:Emax}
\end{equation}
which, when the growth starts from nonspinning BHs, is the mass-energy supplied minus the final irreducible mass. The value of $R$ thus tells at a glance how a growth process divides its energy output between the prompt and the stored part. For $R<1$ the process stores more than it radiates and the prompt radiation is less than half of $E_{\rm max}$, and for $R>1$ the radiation dominates. More fundamentally, $R$ ties the dynamics of the BH, which fixes the energy radiated, to its thermodynamics, which through the irreducible mass and hence the horizon area and entropy \cite{1971PhRvL..26.1344H,1973PhRvD...7.2333B} fixes the energy that remains extractable. The release of the stored part is discussed in section~\ref{sec:extraction}.

The results of sections~\ref{sec:accretion}--\ref{sec:merger} show the same pattern in very different regimes. For prograde thin-disk accretion the ratio is below unity for $0.0722<\ahat<0.996$, and it is as low as $0.24$ at intermediate spins. For prograde EMRIs it stays close to the conservative values up to $q=10^{-2}$. For quasi-circular mergers of nonspinning BHs it is close to $0.72$ for all mass ratios above $q\simeq0.3$ and below unity for $q\gtrsim0.0894$. Eccentricity reverses the relation only for nearly radial encounters, and progenitor spins reverse it only when they are large and anti-aligned with the orbital angular momentum.

The exceptions have a common origin. The rotational energy of a BH that starts without spin is of second order in the angular momentum it receives, whereas the energy radiated is of first order in the mass it captures. Storage therefore loses whenever little angular momentum is delivered: at the very beginning of the spin-up of a Schwarzschild BH, in mergers with small mass ratio, in head-on collisions, and when the orbital angular momentum has to cancel anti-aligned spins before it can build up the spin of the remnant. The second kind of exception occurs at the opposite end, close to the saturation spin. There the BH can no longer be spun up, the infalling energy goes increasingly into the irreducible mass, and the energy-storage efficiency falls while the radiative efficiency is at its largest.

The two limits of the merger problem connect smoothly with the accretion problem. At small mass ratio $R\simeq0.0381/q$, which is the conservative test-particle result for a nonrotating BH, and the EMRI calculations of section~\ref{sec:emri} show how radiation reaction corrects that limit at finite $q$. The value $q\simeq0.0894$ at which a single merger of nonspinning BHs breaks even corresponds to a remnant spin of about $0.25$. This is of the same order as, but larger than, the spin $\ahat\simeq0.14$ at which the integrated budget of conservative accretion breaks even, as expected since a merger radiates additional energy during the plunge and the ringdown.

\subsection{Implications for energy extraction}
\label{sec:extraction}
The size of the reservoir bounds what any extraction mechanism can deliver. Our results show that, over most of the parameter space, the energy left in the reservoir by the growth of a BH is larger than the energy that the growth itself released as radiation. In this sense the prompt emission of accretion disks and of merging binaries is the smaller part of the energy budget, and the larger part remains available for later release, on time scales and through channels that are unrelated to the process that stored it. The possibility that a merger remnant embedded in gas powers a jet from its newly acquired rotational energy, mentioned in section~\ref{sec:budget}, is one example.

Two qualifications are necessary. First, $\Erot$ is an upper bound. Any real extraction process increases the irreducible mass, and the energy that can actually be recovered is smaller than $\Erot$~\cite{2024CQGra..41m5019Z,2025PhRvL.134h1403R,2025PhRvR...7a3203R}. A comparison between the energy radiated during growth and the energy eventually extracted would require a model of the extraction, which is outside the scope of this paper. Second, a full reservoir is not sufficient. Extraction needs suitable surroundings, such as a magnetic field threading the horizon or matter in the ergosphere, and these are not guaranteed by the process that stored the energy.

When the progenitors of a merger rotate, the rotational energy of the remnant and the net rotational energy gained must be distinguished. The first is the relevant quantity for the energy available after the merger. The second measures what the merger itself contributed, and it can be negative: a merger of rapidly spinning BHs can destroy rotational energy, turning it into irreducible mass and radiation, even though the remnant rotates rapidly.

\subsection{Limitations and outlook}
\begin{figure}[htbp]
    \centering
    \includegraphics[width=1.0\linewidth,clip]{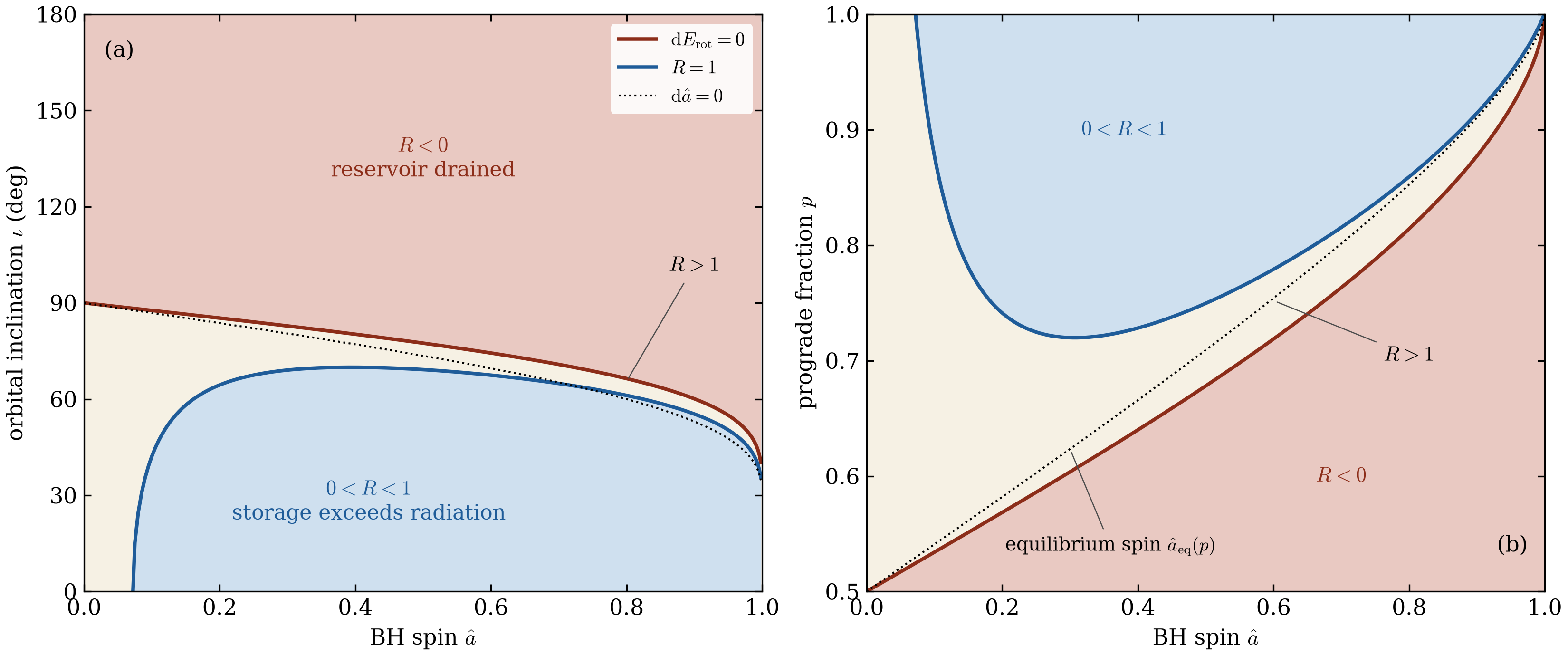}
    \caption{Sign and size of the ratio $R$ of the radiated to the stored energy for accretion that is not equatorial and prograde, in the conservative approximation. Left panel: capture from the innermost stable spherical orbit of inclination $\iota$. Right panel: accretion in aligned and counter-aligned episodes, a fraction $p$ of which are prograde. In both panels the rotational energy decreases in the red region ($R<0$), increases by more than the energy radiated in the blue region ($0<R<1$), and increases by less in between ($R>1$). The dotted curves mark where the spin is stationary.}
    \label{fig:coherence}
\end{figure}

The accretion results rest on a small number of classical models. Geometrically thin, radiatively efficient disks set the equilibrium spin through photon capture; other accretion states have different equilibrium spins. Advection-dominated flows~\cite{1994ApJ...428L..13N} and magnetically arrested disks~\cite{2003PASJ...55L..69N} saturate at lower spins~\cite{2012MNRAS.423.3083M,2024ApJ...960...82L}, in the magnetically arrested case because the jets extract rotational energy while the BH accretes, and their long-term budget may differ from the one obtained here. We have also restricted the analysis to equatorial orbits. Inclined orbits, accretion in randomly oriented episodes~\cite{King:2006uu,King:2008au}, tidal disruption events, thick or tilted flows, and a population of EMRIs with isotropically distributed orbits all deliver less angular momentum along the spin per unit mass, and they move the budget toward smaller storage. The ratio $R$ of the radiated to the stored energy describes all these cases in the same way, since its sign is the sign of the change of the rotational energy. Angular momentum that arrives with random orientation cancels in the angular momentum delivered to the BH but not in the mass, so that incoherent growth lowers the energy stored per unit mass and eventually makes it negative. A positive $R$ therefore identifies growth that is coherent enough to fill the reservoir, $0<R<1$ growth that stores more than it radiates, and a negative $R$ growth that drains the reservoir. Fig.~\ref{fig:coherence} shows two examples, evaluated in the conservative approximation with Eq.~\eqref{eq:SdMirr}. For matter captured from the innermost stable spherical orbit~\cite{Wilkins:1972rs} of inclination $\iota$ (left panel), the stored energy exceeds the radiated energy up to $\iota\simeq70^\circ$ at moderate spins and up to $55^\circ$ at $\ahat=0.9$, and the rotational energy decreases beyond $\iota=77^\circ$ and $60^\circ$ at $\ahat=0.5$ and $0.9$. For accretion in episodes that are either aligned or counter-aligned with the spin~\cite{Bardeen:1975zz,King:2006uu}, a fraction $p$ of them prograde (right panel), more energy is stored than radiated only for $p>0.72$, and the reservoir is drained for $p<0.68$ and $p<0.88$ at $\ahat=0.5$ and $0.9$. Matter accreted with isotropically distributed orbital planes, which is the test-particle limit of an isotropic EMRI population, drains the reservoir at any spin, with $\Erot\propto M^{-11/3}$ at small spin, in agreement with the spin-down found in Ref.~\cite{2003ApJ...585L.101H}. These estimates neglect the evolution of the inclination and the GW emission during an inspiral, and they do not model thick flows or tidal debris, whose $R$ follows in the same way once the energy and the angular momentum that they deliver are known.

The merger results are based on representative configurations: nonspinning quasi-circular binaries of any mass ratio, equal-mass nonspinning eccentric binaries, and spinning binaries with two mass ratios and spin magnitudes up to $0.8$. They do not cover precession systematically, eccentric binaries with unequal masses or with spins, or spins close to extremality, and the results at high eccentricity are limited by the precision of the tabulated remnant parameters. Wider coverage of the binary parameter space by numerical relativity will allow a more complete map. We have also neglected the EM emission and the kinetic energy of the recoil, which is justified in vacuum (section~\ref{sec:budget}) but not necessarily in gas-rich environments.

Several extensions are natural. One is to follow the reservoir of a BH population over cosmic time, combining accretion episodes and mergers, and to look for observational tracers of the stored energy at different redshifts. Another is to apply the bookkeeping to specific populations. Primordial BHs, for example, are expected to form with small spins~\cite{2019JCAP...05..018D}. If such a BH grows by a small amount of accretion and remains at low spin, the energy radiated exceeds the rotational energy stored, whereas a single merger with a companion of comparable mass immediately leaves a remnant in which the stored energy is the larger. The growth channel therefore leaves an imprint on the reservoir, and the presence or absence of relativistic jets at high redshift may help to discriminate between channels. A third is to quantify how well the next-generation GW detectors will measure the spins of the two BHs before the merger, and hence how stringently they can test the net rotational energy relation, which the present data constrain for only two events (section~\ref{sec:lvk}). Finally, the method can be applied to BHs other than Kerr and to reservoirs other than rotation, such as the electromagnetic energy of a charged BH. We leave these topics for future work.

\section{Conclusions}
\label{sec:conclusions}
We have studied how the mass-energy supplied to a growing BH is divided between the energy radiated to infinity, the rotational energy stored in the BH, and the irreducible mass. The division is obtained by following the mass and the irreducible mass together, which fixes the change of the rotational energy $\Erot=M-\Mirr$ in each process. Our main results are the following.
\begin{itemize}
    \item[(i)] For conservative accretion from the ISCO, the radiative efficiency, the energy-storage efficiency and the irreversible fraction are explicit functions of the spin. All six orderings of the three occur for prograde accretion. The energy-storage efficiency exceeds the radiative efficiency for $0.0722<\ahat<0.9993$ and reaches $0.48$ at $\ahat\simeq0.93$. A BH spun up from $\ahat=0$ to $\ahat=1$ radiates $0.55$ times the rotational energy that it stores. Retrograde accretion removes rotational energy and is strongly irreversible.
    \item[(ii)] When the capture of disk photons is included, the BH stores more than the disk radiates for $0.0722<\ahat<0.996$. The relation is reversed in the narrow interval between this limit and the equilibrium spin, and at the equilibrium spin the radiated energy is about $1.6$ times the stored one.
    \item[(iii)] For prograde EMRIs, the GW emission during the transition from inspiral to plunge changes the ratio of the radiated to the stored energy by about $11\%$ at most for $q\leq10^{-2}$ and $\ahat\leq0.99$. Close to extremality it limits the spin to $\sqrt{1-\ahat_{\rm stable}^2}=1.26\,q^{1.03}$, closer to unity than the photon-limited value.
    \item[(iv)] For quasi-circular mergers of nonspinning BHs, the rotational energy of the remnant exceeds the radiated energy for $q\gtrsim0.0894$; for equal masses the ratio of the radiated to the stored energy is $0.72$. The kinetic energy of the recoil is negligible in the budget.
    \item[(v)] The same relation holds for equal-mass nonspinning binaries with eccentricities $e\lesssim0.9$ and for most spin configurations, the exceptions being binaries with large spins anti-aligned with the orbital angular momentum. The net rotational energy gained in a merger of spinning BHs can be smaller than the radiated energy, or negative; it exceeds the radiated energy only for small progenitor spins, $\ahat\lesssim0.2$.
    \item[(vi)] Observationally, all 273 binary BH mergers with released source parameters in the LVK catalogs from GWTC-1 through GWTC-5.0 have a remnant whose rotational energy exceeds the radiated GW energy at the posterior median, and none of them favours the opposite.
\end{itemize}
The statement that growth stores more rotational energy than it radiates is not a universal theorem, since it fails in identifiable parts of the parameter space. It nevertheless holds over most of the range that is relevant for astrophysical BHs, from thin-disk accretion to comparable-mass mergers. Accretion and mergers thus fill a reservoir that is larger than their own radiative output, and this reservoir is what energy-extraction processes can later draw on. %
The bookkeeping presented here thus connects accretion, binary mergers, and energy extraction in terms of BH energy transfer, providing a unified framework that links Kerr BH mechanics to the energy channels; the ratio of the two energies (e.g., Eqs. (\ref{eq:ratioacc}) and (\ref{eq:Rdef})) essentially reflects the properties of BH dynamics (accretion or merger) and BH thermodynamics.

\acknowledgments
We thank J. A. Rueda, R. Ruffini and Y. Wang for helpful discussions on the topic of this work.

\sloppy
This work made use of the IMRPhenomX final-mass and final-spin fits in LALSuite \texttt{lalsimulation}~\cite{lalsuite}, which are built on the nonprecessing numerical-relativity remnant fits of Ref.~\cite{2017PhRvD..95f4024J}; of the RIT catalog of binary BH simulations~\cite{2026arXiv260610104F,2022PhRvD.105l4010H,2017CQGra..34v4001H}; of the surrogate remnant model \texttt{NRSur7dq4Remnant}, as implemented in \texttt{surfinBH}~\cite{2019PhRvR...1c3015V,2019PhRvL.122a1101V}; and of the parameter-estimation data released by the LVK Collaboration with the catalogs GWTC-1 through GWTC-5.0~\cite{2019PhRvX...9c1040A,2024PhRvD.109b2001A,2023PhRvX..13d1039A,2026ApJ..1004L..22A,2026arXiv260527225T}, obtained from the Gravitational Wave Open Science Center (\url{https://gwosc.org}), a service of the LIGO Scientific Collaboration, the Virgo Collaboration and KAGRA. The table of derived quantities for the events used here is available at Ref.~\cite{MyResource2026}.

\bibliographystyle{JHEP}
\bibliography{biblio}

\providecommand{\href}[2]{#2}\begingroup\raggedright\begin{thebibliography}{10}

\bibitem{1963PhRvL..11..237K}
R.P.~{Kerr}, \emph{{Gravitational Field of a Spinning Mass as an Example of
  Algebraically Special Metrics}},
  \href{https://doi.org/10.1103/PhysRevLett.11.237}{\emph{\prl} {\bfseries 11}
  (1963) 237}.

\bibitem{1969NCimR...1..252P}
R.~{Penrose}, \emph{{Gravitational Collapse: the Role of General Relativity}},
  {\emph{Nuovo Cimento Rivista Serie} {\bfseries 1} (1969) 252}.

\bibitem{1971NPhS..229..177P}
R.~{Penrose} and R.M.~{Floyd}, \emph{{Extraction of Rotational Energy from a
  Black Hole}}, \href{https://doi.org/10.1038/physci229177a0}{\emph{Nature
  Physical Science} {\bfseries 229} (1971) 177}.

\bibitem{1977MNRAS.179..433B}
R.D.~{Blandford} and R.L.~{Znajek}, \emph{{Electromagnetic extraction of energy
  from Kerr black holes}},
  \href{https://doi.org/10.1093/mnras/179.3.433}{\emph{\mnras} {\bfseries 179}
  (1977) 433}.

\bibitem{2000PhRvL..85..912L}
A.~{Levinson}, \emph{{Particle Acceleration and Curvature TeV Emission by
  Rotating, Supermassive Black Holes}},
  \href{https://doi.org/10.1103/PhysRevLett.85.912}{\emph{\prl} {\bfseries 85}
  (2000) 912}.

\bibitem{2011ApJ...730..123L}
A.~{Levinson} and F.~{Rieger}, \emph{{Variable TeV Emission as a Manifestation
  of Jet Formation in M87?}},
  \href{https://doi.org/10.1088/0004-637X/730/2/123}{\emph{\apj} {\bfseries
  730} (2011) 123} [\href{https://arxiv.org/abs/1011.5319}{{\ttfamily
  1011.5319}}].

\bibitem{2004MNRAS.350..427K}
S.S.~{Komissarov}, \emph{{Electrodynamics of black hole magnetospheres}},
  \href{https://doi.org/10.1111/j.1365-2966.2004.07598.x}{\emph{\mnras}
  {\bfseries 350} (2004) 427}.

\bibitem{wald1974energy}
R.M.~Wald, \emph{Energy limits on the penrose process}, {\emph{Astrophysical
  Journal, Vol. 191, pp. 231-234 (1974)} {\bfseries 191} (1974) 231}.

\bibitem{2002MNRAS.335..965Y}
Q.~{Yu} and S.~{Tremaine}, \emph{{Observational constraints on growth of
  massive black holes}},
  \href{https://doi.org/10.1046/j.1365-8711.2002.05532.x}{\emph{\mnras}
  {\bfseries 335} (2002) 965}
  [\href{https://arxiv.org/abs/astro-ph/0203082}{{\ttfamily
  astro-ph/0203082}}].

\bibitem{2003ApJ...585L.101H}
S.A.~{Hughes} and R.D.~{Blandford}, \emph{{Black Hole Mass and Spin Coevolution
  by Mergers}}, \href{https://doi.org/10.1086/375495}{\emph{\apjl} {\bfseries
  585} (2003) L101} [\href{https://arxiv.org/abs/astro-ph/0208484}{{\ttfamily
  astro-ph/0208484}}].

\bibitem{2008ApJ...684..822B}
E.~{Berti} and M.~{Volonteri}, \emph{{Cosmological Black Hole Spin Evolution by
  Mergers and Accretion}}, \href{https://doi.org/10.1086/590379}{\emph{\apj}
  {\bfseries 684} (2008) 822}
  [\href{https://arxiv.org/abs/0802.0025}{{\ttfamily 0802.0025}}].

\bibitem{2010A&ARv..18..279V}
M.~{Volonteri}, \emph{{Formation of supermassive black holes}},
  \href{https://doi.org/10.1007/s00159-010-0029-x}{\emph{\aapr} {\bfseries 18}
  (2010) 279} [\href{https://arxiv.org/abs/1003.4404}{{\ttfamily 1003.4404}}].

\bibitem{1972Natur.235...37W}
B.L.~{Webster} and P.~{Murdin}, \emph{{Cygnus X-1-a Spectroscopic Binary with a
  Heavy Companion ?}}, \href{https://doi.org/10.1038/235037a0}{\emph{\nat}
  {\bfseries 235} (1972) 37}.

\bibitem{1972Natur.235..271B}
C.T.~{Bolton}, \emph{{Identification of Cygnus X-1 with HDE 226868}},
  \href{https://doi.org/10.1038/235271b0}{\emph{\nat} {\bfseries 235} (1972)
  271}.

\bibitem{1969Natur.223..690L}
D.~{Lynden-Bell}, \emph{{Galactic Nuclei as Collapsed Old Quasars}},
  \href{https://doi.org/10.1038/223690a0}{\emph{\nat} {\bfseries 223} (1969)
  690}.

\bibitem{1988Natur.333..523R}
M.J.~{Rees}, \emph{{Tidal disruption of stars by black holes of
  {}10$^{6}$-{}10$^{8}$ solar masses in nearby galaxies}},
  \href{https://doi.org/10.1038/333523a0}{\emph{\nat} {\bfseries 333} (1988)
  523}.

\bibitem{2016PhRvL.116f1102A}
{LIGO Scientific Collaboration and Virgo Collaboration}, \emph{{Observation of
  Gravitational Waves from a Binary Black Hole Merger}},
  \href{https://doi.org/10.1103/PhysRevLett.116.061102}{\emph{\prl} {\bfseries
  116} (2016) 061102} [\href{https://arxiv.org/abs/1602.03837}{{\ttfamily
  1602.03837}}].

\bibitem{1970PhRvL..25.1596C}
D.~{Christodoulou}, \emph{{Reversible and Irreversible Transformations in
  Black-Hole Physics}},
  \href{https://doi.org/10.1103/PhysRevLett.25.1596}{\emph{\prl} {\bfseries 25}
  (1970) 1596}.

\bibitem{1971PhRvD...4.3552C}
D.~{Christodoulou} and R.~{Ruffini}, \emph{{Reversible Transformations of a
  Charged Black Hole}},
  \href{https://doi.org/10.1103/PhysRevD.4.3552}{\emph{\prd} {\bfseries 4}
  (1971) 3552}.

\bibitem{1971PhRvL..26.1344H}
S.W.~{Hawking}, \emph{{Gravitational Radiation from Colliding Black Holes}},
  \href{https://doi.org/10.1103/PhysRevLett.26.1344}{\emph{\prl} {\bfseries 26}
  (1971) 1344}.

\bibitem{1973PhRvD...7.2333B}
J.D.~{Bekenstein}, \emph{{Black Holes and Entropy}},
  \href{https://doi.org/10.1103/PhysRevD.7.2333}{\emph{\prd} {\bfseries 7}
  (1973) 2333}.

\bibitem{2024CQGra..41m5019Z}
S.-R.~{Zhang} and M.~{Prakapenia}, \emph{{The transformation of the rotational
  energy of a Kerr black hole}},
  \href{https://doi.org/10.1088/1361-6382/ad51c2}{\emph{Classical and Quantum
  Gravity} {\bfseries 41} (2024) 135019}.

\bibitem{2025PhRvL.134h1403R}
R.~{Ruffini}, M.~{Prakapenia}, H.~{Quevedo} and S.~{Zhang}, \emph{{Single
  versus the Repetitive Penrose Process in a Kerr Black Hole}},
  \href{https://doi.org/10.1103/PhysRevLett.134.081403}{\emph{\prl} {\bfseries
  134} (2025) 081403} [\href{https://arxiv.org/abs/2405.08229}{{\ttfamily
  2405.08229}}].

\bibitem{2025PhRvR...7a3203R}
R.~{Ruffini}, C.L.~{Bianco}, M.~{Prakapenia}, H.~{Quevedo}, J.A.~{Rueda} and
  S.~{Zhang}, \emph{{Role of the irreducible mass in repetitive Penrose energy
  extraction processes in a Kerr black hole}},
  \href{https://doi.org/10.1103/PhysRevResearch.7.013203}{\emph{Physical Review
  Research} {\bfseries 7} (2025) 013203}
  [\href{https://arxiv.org/abs/2405.10459}{{\ttfamily 2405.10459}}].

\bibitem{1968PhRv..174.1559C}
B.~{Carter}, \emph{{Global Structure of the Kerr Family of Gravitational
  Fields}}, \href{https://doi.org/10.1103/PhysRev.174.1559}{\emph{Physical
  Review} {\bfseries 174} (1968) 1559}.

\bibitem{Misner:1973prb}
C.W.~Misner, K.S.~Thorne and J.A.~Wheeler, \emph{{Gravitation}}, W. H. Freeman,
  San Francisco (1973).

\bibitem{1973CMaPh..31..161B}
J.M.~{Bardeen}, B.~{Carter} and S.W.~{Hawking}, \emph{{The four laws of black
  hole mechanics}},
  \href{https://doi.org/10.1007/BF01645742}{\emph{Communications in
  Mathematical Physics} {\bfseries 31} (1973) 161}.

\bibitem{camenzind2007compact}
M.~Camenzind, \emph{Compact objects in astrophysics}, Springer (2007).

\bibitem{2019ApJ...886...82R}
R.~{Ruffini}, R.~{Moradi}, J.A.~{Rueda}, L.~{Becerra}, C.L.~{Bianco},
  C.~{Cherubini} et~al., \emph{{On the GeV Emission of the Type I BdHN GRB
  130427A}}, \href{https://doi.org/10.3847/1538-4357/ab4ce6}{\emph{\apj}
  {\bfseries 886} (2019) 82}
  [\href{https://arxiv.org/abs/1812.00354}{{\ttfamily 1812.00354}}].

\bibitem{1970Natur.226...64B}
J.M.~{Bardeen}, \emph{{Kerr Metric Black Holes}},
  \href{https://doi.org/10.1038/226064a0}{\emph{\nat} {\bfseries 226} (1970)
  64}.

\bibitem{1971ESRSP..52...45R}
R.~{Ruffini} and J.A.~{Wheeler}, \emph{{Relativistic cosmology and space
  platforms.}}, {\emph{ESRO SP} {\bfseries 52} (1971) 45}.

\bibitem{1974bhgw.book.....R}
M.~{Rees}, R.~{Ruffini} and J.A.~{Wheeler}, \emph{{Black holes, gravitational
  waves, and cosmology : an introduction to current research}} (1974).

\bibitem{1972ApJ...178..347B}
J.M.~{Bardeen}, W.H.~{Press} and S.A.~{Teukolsky}, \emph{{Rotating Black Holes:
  Locally Nonrotating Frames, Energy Extraction, and Scalar Synchrotron
  Radiation}}, \href{https://doi.org/10.1086/151796}{\emph{\apj} {\bfseries
  178} (1972) 347}.

\bibitem{2022PhRvL.129p1101M}
A.~{Mummery} and S.~{Balbus}, \emph{{Inspirals from the Innermost Stable
  Circular Orbit of Kerr Black Holes: Exact Solutions and Universal Radial
  Flow}}, \href{https://doi.org/10.1103/PhysRevLett.129.161101}{\emph{\prl}
  {\bfseries 129} (2022) 161101}
  [\href{https://arxiv.org/abs/2209.03579}{{\ttfamily 2209.03579}}].

\bibitem{1974ApJ...191..507T}
K.S.~{Thorne}, \emph{{Disk-Accretion onto a Black Hole. II. Evolution of the
  Hole}}, \href{https://doi.org/10.1086/152991}{\emph{\apj} {\bfseries 191}
  (1974) 507}.

\bibitem{1974ApJ...191..499P}
D.N.~{Page} and K.S.~{Thorne}, \emph{{Disk-Accretion onto a Black Hole.
  Time-Averaged Structure of Accretion Disk}},
  \href{https://doi.org/10.1086/152990}{\emph{\apj} {\bfseries 191} (1974)
  499}.

\bibitem{2000PhRvD..62l4022O}
A.~{Ori} and K.S.~{Thorne}, \emph{{Transition from inspiral to plunge for a
  compact body in a circular equatorial orbit around a massive, spinning black
  hole}}, \href{https://doi.org/10.1103/PhysRevD.62.124022}{\emph{\prd}
  {\bfseries 62} (2000) 124022}
  [\href{https://arxiv.org/abs/gr-qc/0003032}{{\ttfamily gr-qc/0003032}}].

\bibitem{1963PhRv..131..435P}
P.C.~{Peters} and J.~{Mathews}, \emph{{Gravitational Radiation from Point
  Masses in a Keplerian Orbit}},
  \href{https://doi.org/10.1103/PhysRev.131.435}{\emph{Physical Review}
  {\bfseries 131} (1963) 435}.

\bibitem{1964PhRv..136.1224P}
P.C.~{Peters}, \emph{{Gravitational Radiation and the Motion of Two Point
  Masses}}, \href{https://doi.org/10.1103/PhysRev.136.B1224}{\emph{Physical
  Review} {\bfseries 136} (1964) 1224}.

\bibitem{2000PhRvD..62l4021F}
L.S.~{Finn} and K.S.~{Thorne}, \emph{{Gravitational waves from a compact star
  in a circular, inspiral orbit, in the equatorial plane of a massive, spinning
  black hole, as observed by LISA}},
  \href{https://doi.org/10.1103/PhysRevD.62.124021}{\emph{\prd} {\bfseries 62}
  (2000) 124021} [\href{https://arxiv.org/abs/gr-qc/0007074}{{\ttfamily
  gr-qc/0007074}}].

\bibitem{2018ARep...62..940R}
J.F.~{Rodriguez}, J.A.~{Rueda} and R.~{Ruffini}, \emph{{On the Final
  Gravitational Wave Burst from Binary Black Holes Mergers}},
  \href{https://doi.org/10.1134/S1063772918120338}{\emph{Astronomy Reports}
  {\bfseries 62} (2018) 940}.

\bibitem{1982PThPh..67.1788S}
M.~{Sasaki} and T.~{Nakamura}, \emph{{Gravitational Radiation from a Kerr Black
  Hole. I ---Formulation and a Method for Numerical Analysis---}},
  \href{https://doi.org/10.1143/PTP.67.1788}{\emph{Progress of Theoretical
  Physics} {\bfseries 67} (1982) 1788}.

\bibitem{1982PhLA...89...68S}
M.~{Sasaki} and T.~{Nakamura}, \emph{{A class of new perturbation equations for
  the Kerr geometry}},
  \href{https://doi.org/10.1016/0375-9601(82)90507-2}{\emph{Physics Letters A}
  {\bfseries 89} (1982) 68}.

\bibitem{1972PhRvL..29.1114T}
S.A.~{Teukolsky}, \emph{{Rotating Black Holes: Separable Wave Equations for
  Gravitational and Electromagnetic Perturbations}},
  \href{https://doi.org/10.1103/PhysRevLett.29.1114}{\emph{Physical Review
  Letters} {\bfseries 29} (1972) 1114}.

\bibitem{1973ApJ...185..635T}
S.A.~{Teukolsky}, \emph{{Perturbations of a Rotating Black Hole. I. Fundamental
  Equations for Gravitational, Electromagnetic, and Neutrino-Field
  Perturbations}}, \href{https://doi.org/10.1086/152444}{\emph{\apj} {\bfseries
  185} (1973) 635}.

\bibitem{1974ApJ...193..443T}
S.A.~{Teukolsky} and W.H.~{Press}, \emph{{Perturbations of a rotating black
  hole. III - Interaction of the hole with gravitational and electromagnetic
  radiation}}, \href{https://doi.org/10.1086/153180}{\emph{\apj} {\bfseries
  193} (1974) 443}.

\bibitem{2020PhRvD.101f4026B}
O.~{Burke}, J.~{Gair} and J.~{Sim{\'o}n}, \emph{{Transition from inspiral to
  plunge: A complete near-extremal trajectory and associated waveform}},
  \href{https://doi.org/10.1103/PhysRevD.101.064026}{\emph{\prd} {\bfseries
  101} (2020) 064026} [\href{https://arxiv.org/abs/1909.12846}{{\ttfamily
  1909.12846}}].

\bibitem{2020CQGra..37i5013C}
G.~{Comp{\`e}re}, K.~{Fransen} and C.~{Jonas}, \emph{{Transition from inspiral
  to plunge into a highly spinning black hole}},
  \href{https://doi.org/10.1088/1361-6382/ab79d3}{\emph{Classical and Quantum
  Gravity} {\bfseries 37} (2020) 095013}
  [\href{https://arxiv.org/abs/1909.12848}{{\ttfamily 1909.12848}}].

\bibitem{Bartos:2016dgn}
I.~Bartos, B.~Kocsis, Z.~Haiman and S.~M{\'a}rka, \emph{{Rapid and Bright
  Stellar-mass Binary Black Hole Mergers in Active Galactic Nuclei}},
  \href{https://doi.org/10.3847/1538-4357/835/2/165}{\emph{Astrophys. J.}
  {\bfseries 835} (2017) 165}
  [\href{https://arxiv.org/abs/1602.03831}{{\ttfamily 1602.03831}}].

\bibitem{Stone:2016wzz}
N.C.~Stone, B.D.~Metzger and Z.~Haiman, \emph{{Assisted inspirals of stellar
  mass black holes embedded in AGN discs: solving the {\textquoteleft}final au
  problem{\textquoteright}}},
  \href{https://doi.org/10.1093/mnras/stw2260}{\emph{Mon. Not. Roy. Astron.
  Soc.} {\bfseries 464} (2017) 946}
  [\href{https://arxiv.org/abs/1602.04226}{{\ttfamily 1602.04226}}].

\bibitem{Lippai:2008fx}
Z.~Lippai, Z.~Frei and Z.~Haiman, \emph{{Prompt Shocks in the Gas Disk Around a
  Recoiling Supermassive Black Hole Binary}},
  \href{https://doi.org/10.1086/587034}{\emph{Astrophys. J. Lett.} {\bfseries
  676} (2008) L5} [\href{https://arxiv.org/abs/0801.0739}{{\ttfamily
  0801.0739}}].

\bibitem{McKernan:2019hqs}
B.~McKernan, K.E.S.~Ford, I.~Bartos, M.J.~Graham, W.~Lyra, S.~Marka et~al.,
  \emph{{Ram-pressure stripping of a kicked Hill sphere: Prompt electromagnetic
  emission from the merger of stellar mass black holes in an AGN accretion
  disk}}, \href{https://doi.org/10.3847/2041-8213/ab4886}{\emph{Astrophys. J.
  Lett.} {\bfseries 884} (2019) L50}
  [\href{https://arxiv.org/abs/1907.03746}{{\ttfamily 1907.03746}}].

\bibitem{Graham:2020gwr}
M.J.~Graham et~al., \emph{{Candidate Electromagnetic Counterpart to the Binary
  Black Hole Merger Gravitational Wave Event S190521g}},
  \href{https://doi.org/10.1103/PhysRevLett.124.251102}{\emph{Phys. Rev. Lett.}
  {\bfseries 124} (2020) 251102}
  [\href{https://arxiv.org/abs/2006.14122}{{\ttfamily 2006.14122}}].

\bibitem{vanDokkum:2023wed}
P.~van Dokkum et~al., \emph{{A Candidate Runaway Supermassive Black Hole
  Identified by Shocks and Star Formation in its Wake}},
  \href{https://doi.org/10.3847/2041-8213/acba86}{\emph{Astrophys. J. Lett.}
  {\bfseries 946} (2023) L50}
  [\href{https://arxiv.org/abs/2302.04888}{{\ttfamily 2302.04888}}].

\bibitem{Zhang:2025mci}
S.-R.~Zhang, Y.~Wang, Y.-F.~Yuan, H.~Tagawa, Y.-F.~Wei, L.~Li et~al.,
  \emph{{LVK S241125n: Massive Binary Black Hole Merger Produces Gamma Ray
  Burst in Active Galactic Nucleus Disk}},
  \href{https://doi.org/10.3847/1538-4357/ae3319}{\emph{Astrophys. J.}
  {\bfseries 998} (2026) 171}
  [\href{https://arxiv.org/abs/2505.10395}{{\ttfamily 2505.10395}}].

\bibitem{Tagawa:2023uqa}
H.~Tagawa, S.S.~Kimura, Z.~Haiman, R.~Perna and I.~Bartos, \emph{{Observable
  Signature of Merging Stellar-mass Black Holes in Active Galactic Nuclei}},
  \href{https://doi.org/10.3847/1538-4357/acc4bb}{\emph{Astrophys. J.}
  {\bfseries 950} (2023) 13}
  [\href{https://arxiv.org/abs/2301.07111}{{\ttfamily 2301.07111}}].

\bibitem{Bekenstein:1973zz}
J.D.~Bekenstein, \emph{{Gravitational-Radiation Recoil and Runaway Black
  Holes}}, \href{https://doi.org/10.1086/152255}{\emph{Astrophys. J.}
  {\bfseries 183} (1973) 657}.

\bibitem{lalsuite}
{LIGO Scientific Collaboration}, {Virgo Collaboration} and {KAGRA
  Collaboration}, ``{LVK} {A}lgorithm {L}ibrary - {LALS}uite.'' Free software
  (GPL), 2018.
\newblock 10.7935/GT1W-FZ16.

\bibitem{2017PhRvD..95f4024J}
X.~{Jim{\'e}nez-Forteza}, D.~{Keitel}, S.~{Husa}, M.~{Hannam}, S.~{Khan} and
  M.~{P{\"u}rrer}, \emph{{Hierarchical data-driven approach to fitting
  numerical relativity data for nonprecessing binary black holes with an
  application to final spin and radiated energy}},
  \href{https://doi.org/10.1103/PhysRevD.95.064024}{\emph{\prd} {\bfseries 95}
  (2017) 064024} [\href{https://arxiv.org/abs/1611.00332}{{\ttfamily
  1611.00332}}].

\bibitem{Gonzalez:2006md}
J.A.~Gonzalez, U.~Sperhake, B.~Bruegmann, M.~Hannam and S.~Husa, \emph{{Total
  recoil: The Maximum kick from nonspinning black-hole binary inspiral}},
  \href{https://doi.org/10.1103/PhysRevLett.98.091101}{\emph{Phys. Rev. Lett.}
  {\bfseries 98} (2007) 091101}
  [\href{https://arxiv.org/abs/gr-qc/0610154}{{\ttfamily gr-qc/0610154}}].

\bibitem{Lousto:2019lyf}
C.O.~Lousto and J.~Healy, \emph{{Kicking gravitational wave detectors with
  recoiling black holes}},
  \href{https://doi.org/10.1103/PhysRevD.100.104039}{\emph{Phys. Rev. D}
  {\bfseries 100} (2019) 104039}
  [\href{https://arxiv.org/abs/1908.04382}{{\ttfamily 1908.04382}}].

\bibitem{2018JCAP...02..030R}
J.F.~{Rodr{\'\i}guez}, J.A.~{Rueda} and R.~{Ruffini}, \emph{{Comparison and
  contrast of test-particle and numerical-relativity waveform templates}},
  \href{https://doi.org/10.1088/1475-7516/2018/02/030}{\emph{\jcap} {\bfseries
  2018} (2018) 030} [\href{https://arxiv.org/abs/1706.07704}{{\ttfamily
  1706.07704}}].

\bibitem{2025PhRvL.135k1403A}
A.G.~{Abac}, I.~{Abouelfettouh}, F.~{Acernese}, K.~{Ackley}, C.~{Adamcewicz},
  S.~{Adhicary} et~al., \emph{{GW250114: Testing Hawking's Area Law and the
  Kerr Nature of Black Holes}},
  \href{https://doi.org/10.1103/kw5g-d732}{\emph{\prl} {\bfseries 135} (2025)
  111403} [\href{https://arxiv.org/abs/2509.08054}{{\ttfamily 2509.08054}}].

\bibitem{Nagar:2006xv}
A.~Nagar, T.~Damour and A.~Tartaglia, \emph{{Binary black hole merger in the
  extreme mass ratio limit}},
  \href{https://doi.org/10.1088/0264-9381/24/12/S08}{\emph{Class. Quant. Grav.}
  {\bfseries 24} (2007) S109}
  [\href{https://arxiv.org/abs/gr-qc/0612096}{{\ttfamily gr-qc/0612096}}].

\bibitem{Bernuzzi:2010ty}
S.~Bernuzzi and A.~Nagar, \emph{{Binary black hole merger in the
  extreme-mass-ratio limit: a multipolar analysis}},
  \href{https://doi.org/10.1103/PhysRevD.81.084056}{\emph{Phys. Rev. D}
  {\bfseries 81} (2010) 084056}
  [\href{https://arxiv.org/abs/1003.0597}{{\ttfamily 1003.0597}}].

\bibitem{Buonanno:2007sv}
A.~Buonanno, L.E.~Kidder and L.~Lehner, \emph{{Estimating the final spin of a
  binary black hole coalescence}},
  \href{https://doi.org/10.1103/PhysRevD.77.026004}{\emph{Phys. Rev. D}
  {\bfseries 77} (2008) 026004}
  [\href{https://arxiv.org/abs/0709.3839}{{\ttfamily 0709.3839}}].

\bibitem{2026arXiv260610104F}
G.~{Ficarra}, J.~{Healy} and C.O.~{Lousto}, \emph{{The Fifth RIT Catalog of
  Binary Black Hole Simulations: Multiple-Resolution Studies of Eccentric
  Orbits}}, \href{https://doi.org/10.48550/arXiv.2606.10104}{\emph{arXiv
  e-prints} (2026) arXiv:2606.10104}
  [\href{https://arxiv.org/abs/2606.10104}{{\ttfamily 2606.10104}}].

\bibitem{2022PhRvD.105l4010H}
J.~{Healy} and C.O.~{Lousto}, \emph{{Fourth RIT binary black hole simulations
  catalog: Extension to eccentric orbits}},
  \href{https://doi.org/10.1103/PhysRevD.105.124010}{\emph{\prd} {\bfseries
  105} (2022) 124010} [\href{https://arxiv.org/abs/2202.00018}{{\ttfamily
  2202.00018}}].

\bibitem{2017CQGra..34v4001H}
J.~{Healy}, C.O.~{Lousto}, Y.~{Zlochower} and M.~{Campanelli}, \emph{{The RIT
  binary black hole simulations catalog}},
  \href{https://doi.org/10.1088/1361-6382/aa91b1}{\emph{Classical and Quantum
  Gravity} {\bfseries 34} (2017) 224001}
  [\href{https://arxiv.org/abs/1703.03423}{{\ttfamily 1703.03423}}].

\bibitem{1993PhRvL..71.2851A}
P.~{Anninos}, D.~{Hobill}, E.~{Seidel}, L.~{Smarr} and W.-M.~{Suen},
  \emph{{Collision of two black holes}},
  \href{https://doi.org/10.1103/PhysRevLett.71.2851}{\emph{\prl} {\bfseries 71}
  (1993) 2851} [\href{https://arxiv.org/abs/gr-qc/9309016}{{\ttfamily
  gr-qc/9309016}}].

\bibitem{2019PhRvR...1c3015V}
V.~{Varma}, S.E.~{Field}, M.A.~{Scheel}, J.~{Blackman}, D.~{Gerosa},
  L.C.~{Stein} et~al., \emph{{Surrogate models for precessing binary black hole
  simulations with unequal masses}},
  \href{https://doi.org/10.1103/PhysRevResearch.1.033015}{\emph{Physical Review
  Research} {\bfseries 1} (2019) 033015}
  [\href{https://arxiv.org/abs/1905.09300}{{\ttfamily 1905.09300}}].

\bibitem{2019PhRvL.122a1101V}
V.~{Varma}, D.~{Gerosa}, L.C.~{Stein}, F.~{H{\'e}bert} and H.~{Zhang},
  \emph{{High-Accuracy Mass, Spin, and Recoil Predictions of Generic Black-Hole
  Merger Remnants}},
  \href{https://doi.org/10.1103/PhysRevLett.122.011101}{\emph{\prl} {\bfseries
  122} (2019) 011101} [\href{https://arxiv.org/abs/1809.09125}{{\ttfamily
  1809.09125}}].

\bibitem{2019PhRvX...9c1040A}
{The LIGO Scientific Collaboration} and {the Virgo Collaboration},
  \emph{{GWTC-1: A Gravitational-Wave Transient Catalog of Compact Binary
  Mergers Observed by LIGO and Virgo during the First and Second Observing
  Runs}}, \href{https://doi.org/10.1103/PhysRevX.9.031040}{\emph{Physical
  Review X} {\bfseries 9} (2019) 031040}
  [\href{https://arxiv.org/abs/1811.12907}{{\ttfamily 1811.12907}}].

\bibitem{2024PhRvD.109b2001A}
{The LIGO Scientific Collaboration} and {the Virgo Collaboration},
  \emph{{GWTC-2.1: Deep extended catalog of compact binary coalescences
  observed by LIGO and Virgo during the first half of the third observing
  run}}, \href{https://doi.org/10.1103/PhysRevD.109.022001}{\emph{\prd}
  {\bfseries 109} (2024) 022001}
  [\href{https://arxiv.org/abs/2108.01045}{{\ttfamily 2108.01045}}].

\bibitem{2023PhRvX..13d1039A}
{The LIGO Scientific Collaboration} and {the Virgo Collaboration},
  \emph{{GWTC-3: Compact Binary Coalescences Observed by LIGO and Virgo during
  the Second Part of the Third Observing Run}},
  \href{https://doi.org/10.1103/PhysRevX.13.041039}{\emph{Physical Review X}
  {\bfseries 13} (2023) 041039}
  [\href{https://arxiv.org/abs/2111.03606}{{\ttfamily 2111.03606}}].

\bibitem{2026ApJ..1004L..22A}
{The LIGO Scientific Collaboration}, {the Virgo Collaboration} and {the KAGRA
  Collaboration}, \emph{{GWTC-4.0: Updating the Gravitational-wave Transient
  Catalog with Observations from the First Part of the Fourth
  LIGO--Virgo--KAGRA Observing Run}},
  \href{https://doi.org/10.3847/2041-8213/ae2c74}{\emph{\apjl} {\bfseries 1004}
  (2026) L22}.

\bibitem{2026arXiv260527225T}
{The LIGO Scientific Collaboration}, {the Virgo Collaboration} and {the KAGRA
  Collaboration}, \emph{{GWTC-5.0: Observations from the Second Part of the
  Fourth LIGO-Virgo-KAGRA Observing Run and Updates to the Gravitational-Wave
  Transient Catalog}},
  \href{https://doi.org/10.48550/arXiv.2605.27225}{\emph{arXiv e-prints} (2026)
  arXiv:2605.27225} [\href{https://arxiv.org/abs/2605.27225}{{\ttfamily
  2605.27225}}].

\bibitem{MyResource2026}
S.~{Zhang}, \emph{{LVK} gravitational-wave remnant rotational energy versus
  radiated energy},  2026.
\newblock 10.5281/zenodo.22027551.

\bibitem{LIGOScientific:2025brd}
{\scshape LIGO Scientific, Virgo, KAGRA} collaboration, \emph{{GW241011 and
  GW241110: Exploring Binary Formation and Fundamental Physics with Asymmetric,
  High-spin Black Hole Coalescences}},
  \href{https://doi.org/10.3847/2041-8213/ae0d54}{\emph{Astrophys. J. Lett.}
  {\bfseries 993} (2025) L21}
  [\href{https://arxiv.org/abs/2510.26931}{{\ttfamily 2510.26931}}].

\bibitem{2025ApJ...993L..25A}
{The LIGO Scientific Collaboration}, {the Virgo Collaboration} and {the KAGRA
  Collaboration}, \emph{{GW231123: A Binary Black Hole Merger with Total Mass
  190--265 M$_{{\ensuremath{\odot}}}$}},
  \href{https://doi.org/10.3847/2041-8213/ae0c9c}{\emph{\apjl} {\bfseries 993}
  (2025) L25} [\href{https://arxiv.org/abs/2507.08219}{{\ttfamily
  2507.08219}}].

\bibitem{Punturo:2010zz}
M.~Punturo et~al., \emph{{The Einstein Telescope: A third-generation
  gravitational wave observatory}},
  \href{https://doi.org/10.1088/0264-9381/27/19/194002}{\emph{Class. Quant.
  Grav.} {\bfseries 27} (2010) 194002}.

\bibitem{Reitze:2019iox}
D.~Reitze et~al., \emph{{Cosmic Explorer: The U.S. Contribution to
  Gravitational-Wave Astronomy beyond LIGO}}, {\emph{Bull. Am. Astron. Soc.}
  {\bfseries 51} (2019) 035}
  [\href{https://arxiv.org/abs/1907.04833}{{\ttfamily 1907.04833}}].

\bibitem{1994ApJ...428L..13N}
R.~{Narayan} and I.~{Yi}, \emph{{Advection-dominated Accretion: A Self-similar
  Solution}}, \href{https://doi.org/10.1086/187381}{\emph{\apjl} {\bfseries
  428} (1994) L13} [\href{https://arxiv.org/abs/astro-ph/9403052}{{\ttfamily
  astro-ph/9403052}}].

\bibitem{2003PASJ...55L..69N}
R.~{Narayan}, I.V.~{Igumenshchev} and M.A.~{Abramowicz}, \emph{{Magnetically
  Arrested Disk: an Energetically Efficient Accretion Flow}},
  \href{https://doi.org/10.1093/pasj/55.6.L69}{\emph{\pasj} {\bfseries 55}
  (2003) L69} [\href{https://arxiv.org/abs/astro-ph/0305029}{{\ttfamily
  astro-ph/0305029}}].

\bibitem{2012MNRAS.423.3083M}
J.C.~{McKinney}, A.~{Tchekhovskoy} and R.D.~{Blandford}, \emph{{General
  relativistic magnetohydrodynamic simulations of magnetically choked accretion
  flows around black holes}},
  \href{https://doi.org/10.1111/j.1365-2966.2012.21074.x}{\emph{\mnras}
  {\bfseries 423} (2012) 3083}
  [\href{https://arxiv.org/abs/1201.4163}{{\ttfamily 1201.4163}}].

\bibitem{2024ApJ...960...82L}
B.~{Lowell}, J.~{Jacquemin-Ide}, A.~{Tchekhovskoy} and A.~{Duncan},
  \emph{{Rapid Black Hole Spin-down by Thick Magnetically Arrested Disks}},
  \href{https://doi.org/10.3847/1538-4357/ad09af}{\emph{\apj} {\bfseries 960}
  (2024) 82} [\href{https://arxiv.org/abs/2302.01351}{{\ttfamily 2302.01351}}].

\bibitem{King:2006uu}
A.R.~King and J.E.~Pringle, \emph{{Growing Supermassive Black Holes by Chaotic
  Accretion}},
  \href{https://doi.org/10.1111/j.1745-3933.2006.00249.x}{\emph{Mon. Not. Roy.
  Astron. Soc.} {\bfseries 373} (2006) L93}
  [\href{https://arxiv.org/abs/astro-ph/0609598}{{\ttfamily
  astro-ph/0609598}}].

\bibitem{King:2008au}
A.R.~King, J.E.~Pringle and J.A.~Hofmann, \emph{{The Evolution of Black Hole
  Mass and Spin in Active Galactic Nuclei}},
  \href{https://doi.org/10.1111/j.1365-2966.2008.12943.x}{\emph{Mon. Not. Roy.
  Astron. Soc.} {\bfseries 385} (2008) 1621}
  [\href{https://arxiv.org/abs/0801.1564}{{\ttfamily 0801.1564}}].

\bibitem{Wilkins:1972rs}
D.C.~Wilkins, \emph{{Bound Geodesics in the Kerr Metric}},
  \href{https://doi.org/10.1103/PhysRevD.5.814}{\emph{Phys. Rev. D} {\bfseries
  5} (1972) 814}.

\bibitem{Bardeen:1975zz}
J.M.~Bardeen and J.A.~Petterson, \emph{{The Lense-Thirring Effect and Accretion
  Disks around Kerr Black Holes}},
  \href{https://doi.org/10.1086/181711}{\emph{Astrophys. J. Lett.} {\bfseries
  195} (1975) L65}.

\bibitem{2019JCAP...05..018D}
V.~{De Luca}, V.~{Desjacques}, G.~{Franciolini}, A.~{Malhotra} and A.~{Riotto},
  \emph{{The initial spin probability distribution of primordial black holes}},
  \href{https://doi.org/10.1088/1475-7516/2019/05/018}{\emph{\jcap} {\bfseries
  2019} (2019) 018} [\href{https://arxiv.org/abs/1903.01179}{{\ttfamily
  1903.01179}}].

\end{thebibliography}\endgroup

\end{document}